\documentclass[11pt]{article}
\usepackage[centertags]{amsmath}
\usepackage[square, comma, sort&compress,numbers]{natbib}
\usepackage{array,multirow}
\numberwithin{equation}{section}
\usepackage{amssymb,amsfonts,amsthm}
\usepackage{graphicx}
\usepackage{color}
\usepackage{mathtools,bm}
\usepackage{accents}
\usepackage{soul}

\usepackage{epsfig}
\usepackage{bbold}

\usepackage{wrapfig}
\usepackage{float}
\usepackage{soul}
\usepackage{tkz-euclide}
\usepackage{braket}

\usepackage{tikz,pgf}
\usetikzlibrary{shapes}
\usetikzlibrary{calc}
\usetikzlibrary{decorations.pathmorphing}
\usetikzlibrary{decorations.pathreplacing,shapes.misc}
\usetikzlibrary{positioning}
\usetikzlibrary{arrows}
\usetikzlibrary{decorations.markings}
\usetikzlibrary{shadings}

\usetikzlibrary{intersections}

\definecolor{flatblue}{RGB}{0,157,205}
\definecolor{thermalpink}{RGB}{224,0,112}

\def\be{\be}
\def\ee{\ee}
\def\ba{\begin{array}}
\def\ea{\end{array}}

\def\bst{\begin{split}}
\def\est{\end{split}}

\def\1{\tilde{1}}
\def\2{\tilde{2}}
\def\3{\tilde{3}}

\newdimen\tableauside\tableauside=1.0ex
\newdimen\tableaurule\tableaurule=0.4pt
\newdimen\tableaustep
\def\phantomhrule#1{\hbox{\vbox to0pt{\hrule height\tableaurule
width#1\vss}}}
\def\phantomvrule#1{\vbox{\hbox to0pt{\vrule width\tableaurule
height#1\hss}}}
\def\sqr{\vbox{%
\phantomhrule\tableaustep

\hbox{\phantomvrule\tableaustep\kern\tableaustep\phantomvrule\tableaustep}%
\hbox{\vbox{\phantomhrule\tableauside}\kern-\tableaurule}}}
\def\squares#1{\hbox{\count0=#1\noindent\loop\sqr
\advance\count0 by-1 \ifnum\count0>0\repeat}}
\def\tableau#1{\vcenter{\offinterlineskip
\tableaustep=\tableauside\advance\tableaustep by-\tableaurule
\kern\normallineskip\hbox
{\kern\normallineskip\vbox
{\gettableau#1 0 }%
\kern\normallineskip\kern\tableaurule}%
\kern\normallineskip\kern\tableaurule}}
\def\gettableau#1 {\ifnum#1=0\let\next=\null\else
\squares{#1}\let\next=\gettableau\fi\next}

\newcommand{\bref}[1]{\textbf{\ref{#1}}}

\newcommand{\RR}{\mathbb{R}}

\newcommand{\ZZ}{\mathbb{Z}}

\def\cC{\mathcal{C}}
\def\cD{\mathcal{D}}
\def\cE{\mathcal{E}}
\def\cF{\mathcal{F}}

\def\cH{\mathcal{H}}

\def\cO{\mathcal{O}}

\numberwithin{equation}{section} \makeatletter
\@addtoreset{equation}{section}

\def\be{\begin{equation}}
\def\ee{\end{equation}}
\def\ba{\begin{array}}
\def\ea{\end{array}}

\def\ba{\begin{array}}
\def\ea{\end{array}}

\def\Li2{\operatorname{Li_2}}

\newcommand{\zb}{\bar{z}}

\def\Tr{\operatorname{Tr}}
\def\C2{\text{C}_2}

\def\cylS{S_\beta^1\times S^{d-1}}

\def\tcpw{{\tt t}CPW }
\def\tcpws{{\tt t}CPWs }

\def\fcpw{{\tt f}CPW }

\newcommand{\dl}{\Delta}
\newcommand{\td}{\widetilde{\Delta}}

\newcommand{\cOs}{\widetilde{\cO}}
\newcommand{\phis}{\widetilde{\phi}}

\newcommand{\mes}[1]{{\rm d}^d x_{#1}}

\newcommand{\corr}[1]{\langle #1 \rangle}

\tikzset{
    block/.style={
        draw=black,
        line width=0.9pt
    },
    snakeblock/.style={
        draw=black,
        line width=ultra thick
    },
    propagator/.style={
        draw=black,
        line width=2.6pt
    },
}

\usepackage{jheppub}
\makeatletter
\def\@fpheader{\vspace{-.1cm}}
\makeatother

\title{\centering{
    Thermal Conformal Blocks on $S^1_\beta \times S^{d-1}$: Diagonal Kinematics and Analytic Continuation
    }}

\author{Semyon Mandrygin}

\affiliation{I.E. Tamm Department of Theoretical Physics \\P.N. Lebedev Physical
Institute, 119991 Moscow, Russia}

\emailAdd{semyon.mandrygin@gmail.com}

\abstract{We compute thermal one-point conformal blocks on $S^1_\beta \times S^{d-1}$ by relating them to four-point conformal blocks in $\mathbb{R}^d$ restricted to the diagonal kinematics $z = \bar{z}$. For scalar exchange and an external symmetric traceless tensor of arbitrary even spin, analytic continuation of the diagonal conformal block yields a closed-form expression in terms of a finite sum of generalized hypergeometric functions ${}_3F_2$. Moreover, we derive the thermal Casimir equations and recursion relations in the spin of the external operator at fixed exchanged dimension, which follow directly from their diagonal counterparts through a simple change of variables.
}

\begin{document}
\maketitle

\flushbottom

\section{Introduction}
\label{sec:introduction}

In conformal field theory (CFT), observables can be expanded in terms of conformal blocks. These basis functions are completely fixed by conformal symmetry and are thus universal, whereas the expansion coefficients and the operator spectrum depend on the specific model under consideration. This formalism underlies the conformal bootstrap, which constrains CFT data using consistency conditions obeyed by observables \cite{Poland:2018epd, Hartman:2022zik, Bissi:2022mrs}.

For instance, four-point correlation functions in flat space can be expanded in different channels, depending on the particular OPE pairing of the operator insertions. Equating these expansions yields the crossing equations, which constrain the quantum numbers of the primary operators and the OPE coefficients \cite{Belavin:1984vu, Rattazzi:2008pe}. The corresponding four-point conformal blocks have been extensively studied from various perspectives \cite{Dolan:2000ut,Dolan:2003hv, Dolan:2011dv, Simmons-Duffin:2012juh,Hogervorst:2013sma,Penedones:2015aga,Hijano:2015zsa,Isachenkov:2016gim,Hogervorst:2016hal,Kravchuk:2017dzd,Skiba:2019cmf,Fortin:2020ncr}. Although computing them in closed form for general representations of the operators involved remains challenging, a combination of complementary methods provides sufficient control to analyze the bootstrap equations.

In a CFT at finite temperature $T = 1/\beta$, correlation functions must obey the Kubo--Martin--Schwinger (KMS) condition \cite{ElShowk:2011ag}. Temperature reduces conformal symmetry and alters the structure of correlation functions. On $S^1_\beta\times \mathbb{R}^{d-1}$, the residual symmetries fix one-point functions of primary operators up to model-dependent constants, which constitute additional CFT data. Two-point functions can be expanded in terms of thermal conformal blocks that are known explicitly, allowing the KMS condition to be used to bootstrap the thermal one-point coefficients. This program, commonly known as the thermal bootstrap, was initiated in \cite{Iliesiu:2018fao} and is currently being developed through several complementary approaches \cite{Iliesiu:2018zlz,Petkou:2018ynm,Manenti:2019wxs, Alday:2020eua,Marchetto:2023xap,Barrat:2025wbi, Barrat:2025nvu,Niarchos:2025cdg,Buric:2025fye, Guo:2026xyl}.

By contrast, $\cylS$ possesses a substantially richer kinematic structure while introducing no new CFT data. Thermal correlation functions are defined as traces over the Hilbert space $\cH = \bigoplus_{\cO} V_{\cO}$, where $V_{\cO}$ is the (generalized) Verma module built upon a primary operator $\cO$. The contribution of a particular Verma module is encoded in a thermal conformal block, while the corresponding expansion coefficients are the OPE coefficients \cite{Gobeil:2018fzy}.

Consider the thermal one-point function of a symmetric traceless tensor (STT) operator,
\be
\label{th_corr}
\corr{\phi^{\mu_1...\mu_J}(x)}_\beta
=
\Tr_\cH
\left[\phi^{\mu_1...\mu_J}(x)\, q^D \,\right]
\,,
\qquad
q = e^{-\beta}\,,
\ee
where $D$ is the dilatation operator, $\mu_i = 1,\ldots,d$, and $x \in \RR^d$. Its expansion in terms of thermal conformal blocks reads
\be
\label{th_corr_blocks}
\corr{\phi^{\mu_1...\mu_J}(x)}_\beta =
\sum_{\cO} \lambda_{\cO \phi \cO } \, \cF_{\dl}^{\dl_\phi,\mu_1...\mu_J}(q,x)
+
\text{spinning contributions}\,,
\ee
where $\dl_\phi$ and $\dl$ denote the dimensions of the external STT $\phi$ and the exchanged scalar operator $\cO$, respectively. The OPE coefficient $\lambda_{\cO \phi \cO}$ vanishes identically for odd $J$ \cite{Rattazzi:2008pe}; hence, the scalar exchange contributes only to thermal one-point functions of even-spin operators.

The thermal conformal block $\cF_{\dl}^{\dl_\phi,\mu_1\ldots\mu_J}(q,x)$ is defined as a sum over matrix elements within a given Verma module $V_{\cO}$, exhibiting the following asymptotic behavior in the low-temperature regime ($q\to0$) \cite{Gobeil:2018fzy,Alkalaev:2024jxh}:
\be
\label{th_block_bry}
\cF_{\dl}^{\dl_\phi,\mu_1...\mu_J}(q,x) = \frac{q^{\dl}}{|x|^{\dl_\phi}} \left(\widehat{x}^{\mu_1}\ldots\widehat{x}^{\mu_J} - \text{traces} \right) \left(1 + O(q)\right)\,,
\qquad
\widehat{x}^\mu = \frac{x^\mu}{|x|}\,.
\ee
The residual symmetries of the one-point function \eqref{th_corr} are generated by the subalgebra $o(1,1) \oplus o(d)$ commuting with the dilatation operator $D$ \cite{Gobeil:2018fzy}. They completely fix the $x$-dependence of each thermal conformal block (as seen in \eqref{th_block_bry}), which remains a non-trivial function of the thermal parameter $q$. Note that the thermal conformal block \eqref{th_block_bry} is well-defined and non-vanishing for odd $J$, even though it does not appear in the expansion \eqref{th_corr_blocks}.

Computing conformal blocks on $\cylS$ remains far from straightforward, despite important recent progress \cite{Gobeil:2018fzy,Alkalaev:2024jxh,Ammon:2025cdz, Buric:2024kxo, Buric:2025uqt, Buric:2026pes}. Direct summation over descendants becomes combinatorially difficult beyond the lowest orders in $q$. Meanwhile, standard flat-space techniques --- such as Casimir differential equations, recursion relations, and weight-shifting operators --- do not apply directly and require introducing chemical potentials associated with the Cartan generators of spatial rotations \cite{Gobeil:2018fzy, Buric:2024kxo}. Chemical potentials further reduce conformal symmetry, and their study is of independent interest \cite{Buric:2025uqt,Buric:2026pes, Allameh:2024qqp, Benjamin:2024kdg, Anand:2025mfh, Mauro:2026zus, David:2026yis, Advant:2026zft}. Nevertheless, this is an impractical route for computing conformal blocks in the absence of chemical potentials, as taking the zero-potential limit is rarely tractable without closed-form expressions. Beyond the purely scalar case \cite{Buric:2026pes}, however, such explicit formulas are lacking.

The shadow formalism \cite{Ferrara:1972uq,Ferrara:1972ay,Ferrara:1972xe,Ferrara:1972kab,Dobrev:1977qv,Fradkin:1978pp,Fradkin:1996is,Fradkin:1997df} is still applicable on $S^1_\beta\times S^{d-1}$ and allows us to define thermal conformal partial waves ({\tt t}CPWs) \cite{Alkalaev:2024jxh}. Without thermal Casimir equations, we cannot immediately conclude that these decompose into linear combinations of thermal conformal and shadow blocks, although the scalar example suggests that this is the case. In \cite{Alkalaev:2026sha}, a way around this obstruction was proposed by identifying \tcpws as special limits of conformal partial waves in flat space $\RR^d$ and in the presence of a point-like defect. Since the latter, by construction, solve the Casimir equations, they expand into conformal and shadow blocks. Then thermal conformal blocks arise from a recombination of their flat-space or defect counterparts.

In this paper, we develop the approach of \cite{Alkalaev:2026sha} by relating one-point conformal blocks on $S^1_\beta\times S^{d-1}$ to four-point conformal blocks in $\RR^d$. The construction proceeds in two steps. First, we choose a specific configuration of operators in $\RR^d$: the exchanged operator is the external operator in the thermal one-point function, and one of the external operators is the shadow of the operator propagating along the thermal circle. Second, we pass to the {\it diagonal} kinematic regime in which the cross-ratios coincide: $z = \zb = 1-q$. These steps equate the flat-space conformal partial wave ({\tt f}CPW) to the thermal one. Then one of the branches in the analytic continuation of the diagonal conformal block to the low-temperature regime $q \to 0$ turns out to be the thermal conformal block obeying the asymptotic condition \eqref{th_block_bry}. Given the closed-form expression for the former \cite{Hogervorst:2013kva}, this yields an explicit formula for the latter with scalar exchange and an external even-spin STT operator, see \eqref{th_block_even_spin}. For an external scalar ($J=0$), this expression reproduces the known result \cite{Gobeil:2018fzy,Alkalaev:2026sha}.

Importantly, the utility of this correspondence does not rely on knowing closed-form expressions for flat-space blocks. Diagonal and thermal conformal blocks, being related through analytic continuation, solve the same differential equation around different singular points. Consequently, the thermal Casimir equation follows from its diagonal counterpart via a simple change of variables, yielding a fourth-order ordinary differential equation (ODE) that reduces to a third-order one when the external operator in the thermal one-point function is a scalar. Furthermore, recursion relations in spin at fixed external dimensions have proven effective for deriving explicit formulas for diagonal conformal blocks \cite{Hogervorst:2013kva}. The correspondence directly maps them into recursion relations in the spin of the external operator at fixed exchanged dimension. Combined with the thermal Casimir equations, they allow thermal blocks to be constructed without relying on closed-form solutions in flat space. In particular, solving the recursion relations for an external spin-$1$ operator, we reproduce the expression previously obtained in $d=3$ in \cite{Buric:2024kxo}.

The paper is organized as follows. In Section \bref{sec:shadow}, we introduce flat-space and thermal conformal partial waves and establish the relation between them. Section \bref{sec:diagonal} collects the Casimir equations, recursion relations, and closed-form solutions for conformal blocks in diagonal kinematics. In Section \bref{sec:thermal_blocks}, we translate these results into the thermal Casimir equations, recursion relations, and closed-form solutions for thermal conformal blocks. The latter are compared with low-spin expressions available in the literature. Section \bref{sec:discussion} summarizes our results and discusses future directions. Finally, Appendix \bref{app:functions} lists the special function identities used throughout the paper, while Appendix \bref{app:diagonal_continuation} provides the details of the analytic continuation of the diagonal conformal blocks.

\section{Conformal partial waves on different backgrounds}
\label{sec:shadow}
In this Section, we introduce conformal partial waves in flat space $\RR^d$ and on the thermal background $S^1_\beta \times S^{d-1}$. They can be defined by inserting a projector constructed within the shadow formalism \cite{Ferrara:1972uq,Ferrara:1972ay,Ferrara:1972xe,Ferrara:1972kab,Dobrev:1977qv,Fradkin:1978pp,Fradkin:1996is,Fradkin:1997df} either into vacuum correlation functions \cite{Simmons-Duffin:2012juh} or into the thermal trace \cite{Alkalaev:2024jxh, Alkalaev:2026sha}. We bypass this derivation and start directly from the known integral representations. Following the strategy proposed in \cite{Alkalaev:2026sha}, we then show that, for a particular choice of operator representations and positions in $\RR^d$, the flat-space conformal partial wave reduces to its thermal counterpart.
 Evaluating the latter thus boils down to taking a special limit of the former.

\subsection{Flat-space conformal partial waves}
\label{sec:CPW_flat}
Consider the four-point flat-space conformal partial wave ({{\tt f}CPW})\footnote{The ordering of the external operators $\cO_i$ on the right-hand side is determined by the OPE channel whose conformal blocks we aim to study. We fix this channel by pairing $(\cO_1\cO_2)$ and $(\cO_3\cO_4)$.}
\be
\label{CPW_3pt_functions}
\Psi_{\dl_\phi,J}^{\dl_1,...,\dl_4}(x_1,...,x_4)
=
\int_{\RR^d}\mes{0}\,
\corr{\cO_1(x_1)\cO_2(x_2)\phi^{\mu(J)}(x_0)}
\corr{\phis_{\mu(J)}(x_0) \cO_3(x_3)\cO_4(x_4)}\,,
\ee
where $\dl_i$ are the dimensions of the external scalar operators $\cO_i$, and $\dl_\phi$ and $J$ are the dimension and spin of the exchanged operator $\phi$, which is a symmetric traceless tensor (STT):
\be
\label{phi_spin}
\phi^{\mu_1\ldots\mu_J}(x)
\equiv \phi^{\mu(J)}(x)\,,
\qquad
\delta_{\mu_1\mu_2}\phi^{\mu_1\mu_2\mu(J-2)}(x)=0\,.
\ee
The shadow operator $\phis$ has dual conformal dimension $\td_\phi = d-\dl_\phi$ and the same spin $J$.

Three-point functions are given by \cite{Osborn:1993cr}\footnote{Here, the correlation functions are the conformally covariant structures, with the OPE coefficients omitted.}
\be
\label{corr_3pt}
\corr{\cO_i(x_i)\cO_j(x_j)\phi^{\mu(J)}(x_0)}
=
\frac{\big(\widehat Z^\mu(x_i,x_j|x_0)\big)^J}{|x_{ij}|^{\dl_i+\dl_j-\dl_\phi}
|x_{i0}|^{\dl_i+\dl_\phi-\dl_j}
|x_{j0}|^{\dl_j+\dl_\phi-\dl_i}}
\,,
\ee
where $x_{ij} = x_i-x_j$ and
\be
\label{Z_tensor_structure}
Z^\mu(x_i,x_j|x_k)
=
\frac{x_{ik}^\mu}{x_{ik}^2}
-
\frac{x_{jk}^\mu}{x_{jk}^2}\,,
\qquad
\widehat Z^\mu=\frac{Z^\mu}{|Z|}\,,
\qquad
(\widehat Z^\mu)^J = \widehat{Z}^{\mu_1}\ldots\widehat{Z}^{\mu_J} - \text{traces}\,.
\ee
The contraction of the two symmetric traceless products in \eqref{CPW_3pt_functions} is conveniently encoded as \cite{Dolan:2000ut,Dolan:2011dv}
\be
\label{Gegenbauer_contraction}
(\widehat Z^\mu)^J(\widehat Z'_\mu)^J=
\frac{J!}{2^J(\epsilon)_J}
C_J^{(\epsilon)}(\widehat Z\cdot\widehat Z')\,,
\qquad
\epsilon=\frac d2-1\,,
\ee
where $C_J^{(\epsilon)}$ is the Gegenbauer polynomial \eqref{Gegenbauer_def}, $(\epsilon)_J$ is the Pochhammer symbol \eqref{Pochhammer}, and the dot $\cdot$ denotes the Euclidean inner product.

Applying \eqref{corr_3pt} and \eqref{Gegenbauer_contraction} in \eqref{CPW_3pt_functions} yields
\be
\label{CPW_Gegenbauer}
\begin{aligned}
\Psi_{\dl_\phi,J}^{\dl_1,...,\dl_4}(x_1,...,x_4)
={}&(-1)^J\frac{J!}{2^J(\epsilon)_J}
|x_{12}|^{\dl_\phi-\dl_1-\dl_2}
|x_{34}|^{\td_\phi-\dl_3-\dl_4}
\\
&\times
\int_{\RR^d}\mes{0}\,
\frac{C_J^{(\epsilon)}(t')}
{(x_{01}^2)^{a_1}(x_{02}^2)^{a_2}
 (x_{03}^2)^{a_3}(x_{04}^2)^{a_4}}\,.
\end{aligned}
\ee
The conformally invariant argument of the Gegenbauer polynomial is\footnote{The minus sign is introduced for later convenience. It gives rise to the factor $(-1)^J$ in the first line of \eqref{CPW_Gegenbauer}, since $C_J^{(\epsilon)}(-t') = (-1)^J C_J^{(\epsilon)}(t')$. }
\be
\label{t_flat}
\begin{split}
t'
&=-\widehat Z^\mu(x_1,x_2|x_0)
       \widehat Z_\mu(x_3,x_4|x_0)
\\
&=\frac12
\sqrt{\frac{x_{01}^2x_{02}^2x_{03}^2x_{04}^2}{x_{12}^2x_{34}^2}}
\left(
\frac{x_{13}^2}{x_{01}^2x_{03}^2}
+\frac{x_{24}^2}{x_{02}^2x_{04}^2}
-\frac{x_{14}^2}{x_{01}^2x_{04}^2}
-\frac{x_{23}^2}{x_{02}^2x_{03}^2}
\right)\,.
\end{split}
\ee
The powers of squared distances in the integrand of \eqref{CPW_Gegenbauer} are given by
\be
\begin{aligned}
\label{params_flat}
a_1=\frac{\dl_\phi}{2}-a\,,
\qquad
a_2&=\frac{\dl_\phi}{2}+a\,,
\qquad
a_3=\frac{\td_\phi}{2}+b\,,
\qquad
a_4=\frac{\td_\phi}{2}-b\,,\\
&a_1+a_2+a_3+a_4 = d\,,
\end{aligned}
\ee
with
\be
\label{a_b}
a=-\frac{\dl_{12}}{2}\,,
\qquad
b=\frac{\dl_{34}}{2}\,,
\qquad
\dl_{ij} = \dl_i-\dl_j\,.
\ee
The linear relation among the parameters $a_i$ in \eqref{params_flat} ensures the conformal covariance of the integral in the second line of \eqref{CPW_Gegenbauer} and thus fixes the general form of the conformal partial wave
\be
\label{CPW_leg_bare}
\Psi_{\dl_\phi,J}^{\dl_1,...,\dl_4}(x_1,...,x_4)
=
(-1)^J C_J^{(\epsilon)}(1) \frac{J!}{2^J(\epsilon)_J}\,
W^{\dl_1,...,\dl_4}(x_1,...,x_4)\,
\psi_{\dl_\phi,J}^{a,b}(z,\zb)\,.
\ee
Here, the leg-factor
\be
\label{leg}
W^{\dl_1,...,\dl_4}(x_1,...,x_4)
=
\frac{1}{|x_{12}|^{\dl_1+\dl_2}|x_{34}|^{\dl_3+\dl_4}}
\left(\frac{|x_{14}|}{|x_{24}|}\right)^{2a}
\left(\frac{|x_{14}|}{|x_{13}|}\right)^{2b}\,,
\ee
depends exclusively on the dimensions and positions of the external operators $\cO_i(x_i)$. The prefactor  in \eqref{CPW_leg_bare} is a matter of normalization of the bare \fcpw $\psi_{\dl_\phi,J}^{a,b}$, which in turn depends on the dimension $\dl_\phi$ and the spin $J$ of the exchanged operator $\phi$,  on the differences \eqref{a_b} of external dimensions $\dl_i$, and on the cross-ratios
\be
\label{zz}
z\zb=\frac{x_{12}^2x_{34}^2}{x_{13}^2x_{24}^2}\,,
\qquad
(1-z)(1-\zb)=\frac{x_{14}^2x_{23}^2}{x_{13}^2x_{24}^2}\,.
\ee
The \fcpw also satisfies conformal Casimir equations \cite{Dolan:2011dv, Simmons-Duffin:2012juh}, and thus is a linear combination of conformal and shadow blocks:
\be
\label{CPW_block_shadow}
\psi_{\dl_\phi,J}^{a,b}(z,\zb)
=
S_{\td_\phi,J}^{\dl_3,\dl_4}
G_{\dl_\phi,J}^{a,b}(z,\zb)
+
S_{\dl_\phi,J}^{\dl_1,\dl_2}
G_{\td_\phi,J}^{a,b}(z,\zb)\,.
\ee
This decomposition holds for $|z|<1$, where the four-point function admits an OPE in the pairs $(\cO_1\cO_2)$ and $(\cO_3\cO_4)$. In particular, with the chosen normalization in \eqref{CPW_leg_bare}, in the coincidence limit $x_{12} \to 0$ the conformal block satisfies
\be
\label{flat_block_bry}
G_{\dl_\phi,J}^{a,b}(z,\zb)
=\frac{(z\zb)^{\frac{\dl_\phi}{2}}}{C_J^{(\epsilon)}(1)}
\left[
C_J^{(\epsilon)}\!\left(\frac{z+\zb}{2\sqrt{z\zb}}\right)
+O\!\left(\sqrt{z\zb}\right)
\right]\,,
\qquad z,\zb\to0\,.
\ee
The coefficients in \eqref{CPW_block_shadow} are given by\footnote{The notation for $\Gamma$-functions is specified in \eqref{gammas}.}
\be
\label{shadow_coefficient_S}
S_{\dl_\phi,J}^{\dl_i,\dl_j}
=
\pi^{d/2}
\Gamma\left[
\begin{array}{c c c c}
\dl_\phi-\frac d2\,,\;
\dl_\phi+J-1\,,\;
\frac{\td_\phi+\dl_{ij}+J}{2}\,,\;
\frac{\td_\phi-\dl_{ij}+J}{2}
\\
\dl_\phi-1\,,\;
\td_\phi+J\,,\;
\frac{\dl_\phi+\dl_{ij}+J}{2}\,,\;
\frac{\dl_\phi-\dl_{ij}+J}{2}
\end{array}
\right]\,,
\ee
and can be found from the direct evaluation of the integral \eqref{CPW_Gegenbauer} in the OPE limits $x_{12} \to 0$ and $x_{34} \to 0$. See, e.g., \cite{Dolan:2011dv, Simmons-Duffin:2017nub} for details. Note that the coefficient \eqref{shadow_coefficient_S} depends on the upper dimensions $\dl_i,\dl_j$ only through the difference $\dl_{ij}$.

\subsection{Thermal conformal partial waves}
\label{sec:CPW_thermal}
We now consider the one-point thermal conformal partial wave ({{\tt t}CPW})
\be
\label{tCPW_3pt}
\Upsilon_\dl^{\dl_\phi,\mu(J)}(q,x)
=
q^{\dl}
\int_{\RR^d}\mes{0}\,
\corr{\cOs(x_0) \phi^{\mu(J)}(x) \cO(qx_0)}\,,
\ee
where $\dl$ is the dimension of the scalar operator $\cO$ exchanged along the thermal circle, and the three-point function is given in \eqref{corr_3pt}. The shadow operator $\cOs$ is a scalar and has conformal dimension $\td = d-\dl$.

To obtain an integral representation analogous to \eqref{CPW_Gegenbauer}, we contract the spin indices in \eqref{tCPW_3pt} with an auxiliary tensor structure:
\be
\label{tCPW_indices}
\Upsilon_\dl^{\dl_\phi,J}(q,x) \equiv
(\widehat{x}_\mu)^J \Upsilon_\dl^{\dl_\phi,\mu(J)}(q,x) \,,
\qquad
(\widehat{x}_\mu)^J =
\widehat{x}_{\mu_1}\ldots
\widehat{x}_{\mu_J} - \text{traces}\,.
\ee
Then, applying \eqref{Gegenbauer_contraction} and rescaling the integration variable as $x_0 \to x_0/q$, we obtain the following representation of the {{\tt t}CPW}:
\be
\label{tCPW_Gegenbauer}
\Upsilon_\dl^{\dl_\phi,J}(q,x)
=
\frac{J!}{2^J(\epsilon)_J}
\frac{q^{\td}}{(1-q)^{\td_{\phi}}}
\int_{\RR^d}\mes{0}\,
\frac{C_J^{(\epsilon)}(t)}
{((x_0-x)^2)^{b_1}
 ((x_0-qx)^2)^{b_2}
 (x_0^2)^{b_3}}\,.
\ee
The argument of the Gegenbauer polynomial is
\be
\label{t_thermal}
\begin{split}
t
&=
\widehat{x}_\mu \, \widehat{Z}^\mu (x_0/q, x_0| x )\\
&=
\frac12
\sqrt{\frac{(x_0-x)^2(x_0-qx)^2}{x^2(1-q)^2x_0^2}}
\left(
\frac{x^2-x_0^2}{(x_0-x)^2}
+
\frac{x_0^2-(qx)^2}{(x_0-qx)^2}
\right)\,.
\end{split}
\ee
The powers of squared distances in the integrand of \eqref{tCPW_Gegenbauer} are given by
\be
\begin{aligned}
\label{parameters_thermal}
b_1=\frac{\dl_\phi+\dl-\td}{2}\,,&
\qquad
b_2=\frac{\dl_\phi-\dl+\td}{2}\,,
\qquad
b_3=\frac{\td_\phi}{2}\,, \\
&b_1+b_2+2b_3=d\,.
\end{aligned}
\ee
The linear relation among the powers $b_i$ ensures that the integral in \eqref{tCPW_Gegenbauer} is covariant under the symmetries $o(1,1) \oplus o(d)$ of the thermal correlation function \eqref{th_corr}. Similarly to \eqref{CPW_leg_bare}, these symmetries fix the general form of the \tcpw
\be
\label{tCPW_leg_bare}
\Upsilon_\dl^{\dl_\phi,J}(q,x) = C_J^{(\epsilon)}(1) \frac{J!}{2^J(\epsilon)_J}\, |x|^{-\dl_\phi}  \, \Upsilon_\dl^{\dl_\phi,J}(q)\,.
\ee
With a slight abuse of notation, we use the same symbol $\Upsilon_\dl^{\dl_\phi,J}$ for the bare partial wave.

\subsection{From flat space to thermal background}
\label{sec:flat_to_thermal}
We now establish an explicit relation between the \tcpw and the {{\tt f}CPW}, which is obtained by specializing to a particular configuration of operators in flat space.

First, placing the operators in the \fcpw at positions
\be
\label{diagonal_positions}
x_1=x\,,
\qquad
x_2=q x\,,
\qquad
x_3=0\,,
\qquad
x_4\to\infty\,,
\ee
equates the arguments of the Gegenbauer polynomials in \eqref{t_flat} and \eqref{t_thermal}, i.e., $t'=t$. Furthermore, for this arrangement of points, the cross-ratios \eqref{zz} are restricted to the diagonal:
\be
\label{diagonal_zz}
z=\zb=1-q\,.
\ee
Second, let the dimensions of the operators in the \fcpw be
\be
\label{diagonal_dimensions}
\dl_1=\dl\,,
\qquad
\dl_2=\td\,,
\qquad
\dl_3=\dl_4=\delta\,.
\ee
Then, from \eqref{a_b} it follows that
\be
\label{diagonal_a_b}
a=\frac d2-\dl\,,
\qquad
b=0\,,
\ee
and hence the parameters in \eqref{params_flat} and \eqref{parameters_thermal} coincide: $a_1=b_1$, $a_2=b_2$, and $a_3=a_4=b_3$.

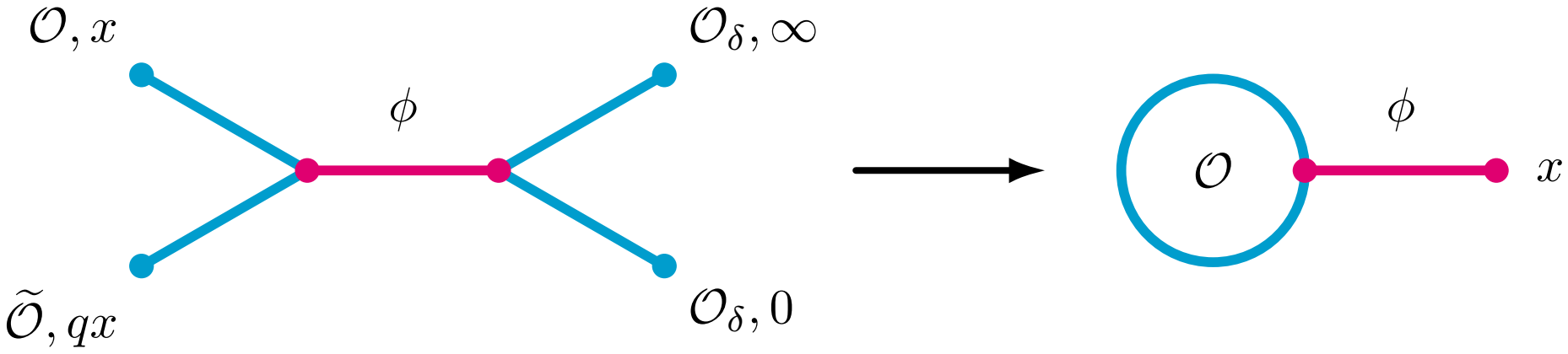
\begin{figure}[t]
\centering

\begin{tikzpicture}[
  line cap=round,
  line join=round,
  flat/.style={
    draw=flatblue,
    line width=2.2pt
  },
  thermal/.style={
    draw=thermalpink,
    line width=2.2pt
  },
  arrow/.style={
    draw=black,
    line width=1.5pt,
    -{Latex[length=3mm,width=2mm]}
  },
  dot/.style={
    circle,
    inner sep=0pt,
    minimum size=5.5pt
  }
]

\def\segmentlength{1.5}

\coordinate (leftvertex)  at (0,0);
\coordinate (rightvertex) at (\segmentlength,0);

\coordinate (upperleft)
  at ($(leftvertex)+(150:\segmentlength)$);

\coordinate (lowerleft)
  at ($(leftvertex)+(210:\segmentlength)$);

\coordinate (upperright)
  at ($(rightvertex)+(30:\segmentlength)$);

\coordinate (lowerright)
  at ($(rightvertex)+(-30:\segmentlength)$);

\draw[flat] (upperleft) -- (leftvertex);
\draw[flat] (lowerleft) -- (leftvertex);
\draw[thermal] (leftvertex) -- (rightvertex);
\draw[flat] (rightvertex) -- (upperright);
\draw[flat] (rightvertex) -- (lowerright);

\node[dot,fill=flatblue] at (upperleft) {};
\node[dot,fill=flatblue] at (lowerleft) {};
\node[dot,fill=flatblue] at (upperright) {};
\node[dot,fill=flatblue] at (lowerright) {};

\node[dot,fill=thermalpink] at (leftvertex) {};
\node[dot,fill=thermalpink] at (rightvertex) {};

\node[above left=2pt]
  at (upperleft)
  {$\mathcal{O},x$};

\node[below left=2pt]
  at (lowerleft)
  {$\widetilde{\mathcal{O}},qx$};

\node[above right=2pt]
  at (upperright)
  {$\mathcal{O}_{\delta},\infty$};

\node[below right=2pt]
  at (lowerright)
  {$\mathcal{O}_{\delta},0$};

\node[above=5pt,text=black]
  at ($(leftvertex)!0.5!(rightvertex)$)
  {$\phi$};

\def\arrowlength{1.5}
\coordinate (arrowstart) at (4.30,0);

\draw[arrow]
  (arrowstart) -- ++(\arrowlength,0);

\coordinate (circlecenter) at (7.10,0);
\def\circleradius{0.72}

\draw[flat]
  (circlecenter) circle[radius=\circleradius];

\node at (circlecenter)
  {$\mathcal{O}$};

\coordinate (circleright)
  at ($(circlecenter)+(0:\circleradius)$);

\coordinate (thermalend)
  at ($(circleright)+(0:\segmentlength)$);

\draw[thermal]
  (circleright) -- (thermalend);

\node[dot,fill=thermalpink]
  at (circleright) {};

\node[dot,fill=thermalpink]
  at (thermalend) {};

\node[above=5pt,text=black]
  at ($(circleright)!0.5!(thermalend)$)
  {$\phi$};

\node[right=5pt]
  at (thermalend)
  {$x$};

\end{tikzpicture}

\caption{Relation between flat-space and thermal conformal blocks. The arrow means the analytic continuation from the domain around $q\to1$ to the domain around $q\to0$.}
\label{fig}
\end{figure}

Combining these observations, we conclude that the \tcpw is the diagonal limit of the \fcpw restricted to the specific configuration \eqref{diagonal_dimensions}:\footnote{Alternatively, the same \tcpw can be identified as the diagonal limit of the conformal partial wave in the presence of a point-like defect \cite{Alkalaev:2026sha}.}
\be
\label{flat_thermal_CPW_relation}
\Upsilon_\dl^{\dl_\phi,J}(q)
=
\frac{q^{\td}}{(1-q)^d}
\psi_{\dl_\phi,J}^{a,0}(1-q,1-q)\,,
\ee
see Figure \bref{fig}. The diagonal limit acts as a mechanism for introducing temperature into flat space.\footnote{A similar perspective appears in \cite{Petkou:2021zhg, Karydas:2023ufs, Karydas:2025tfs}, where the cross-ratios encode temperature and chemical potentials.} The key feature of this relation is that the external and exchanged operators swap roles when passing between the two background geometries. This leads to several notable consequences.

When $|1-q|<1$, the right-hand side of \eqref{flat_thermal_CPW_relation} is evaluated as a linear combination of conformal and shadow blocks \eqref{CPW_block_shadow} with respect to the operator $\phi$, which appears as an external operator on the left-hand side. In contrast, in the domain containing the low-temperature regime $q\to0$, we expect the \tcpw to decompose into a linear combination of thermal conformal and shadow blocks with respect to the operator $\cO$. This operator, along with its shadow partner, appears as an external operator on the right-hand side.

As we show in the subsequent Sections, performing an analytic continuation of the right-hand side from the high-temperature domain around $q\to1$ to the low-temperature domain around $q\to0$ reorganizes the conformal and shadow blocks of $\phi$ into the thermal conformal and shadow blocks of $\cO$. In particular, the thermal conformal block arises as one of the branches in the analytic continuation of the flat-space conformal block. Thus, analytic continuation governs the reorganization of the blocks with respect to different representations. Conversely, a given thermal conformal block can be analytically continued to the high-temperature regime $q\to1$ if needed. Ultimately, evaluating thermal conformal blocks reduces to solving the connection problem for diagonal conformal blocks in flat space.

Finally, let us comment on the choice of the configuration \eqref{diagonal_dimensions}. As mentioned in the Introduction, scalar exchange contributes only to thermal correlators of even-spin STTs. In flat space, we therefore need an operator configuration that allows only even-spin STTs to be exchanged. This condition is indeed satisfied for a four-point function with two identical scalars $\cO_\delta$. Since the bare \fcpw depends only on the differences of external dimensions ($b=0$), the {{\tt t}CPW} is insensitive to the specific value of $\delta$, which makes the operators $\cO_\delta$ {\it auxiliary}. Adjusting them when pursuing spinning or multipoint generalizations will be a subtle problem, but the guiding principle is to reconcile the selection rules on both sides of the correspondence.

\section{Diagonal conformal blocks}
\label{sec:diagonal}
Near the diagonal configuration $\zb=z$, the conformal block, which is a symmetric function of these two variables, can be expanded as
\be
\label{flat_diagonal_expansion}
G(z,\zb)
= f(\xi)+\eta^2 g(\xi)+O_\xi(\eta^4)\,,
\qquad
\xi=\frac{z+\zb}{2}\,,
\qquad
\eta=\frac{z-\zb}{2}\,.
\ee
For brevity, we suppress the dependence on the external and exchanged quantum numbers. The leading term, referred to as the {\it diagonal conformal block}, is normalized according to \eqref{flat_block_bry} as
\be
\label{diagonal_block_bry}
f(z)=z^{\dl_\phi}\big(1+O(z)\big)\,,
\qquad z\to 0\,.
\ee
In the remainder of this section, following \cite{Hogervorst:2013kva}, we review known results for diagonal conformal blocks, including the Casimir equations and recursion relations at fixed external dimensions.\footnote{For related results on diagonal conformal blocks, see, e.g., \cite{El-Showk:2012cjh, Rychkov:2015lca}.} Closed-form solutions are available when $b=0$. In what follows, we assume this condition to hold, since it is precisely the case relevant to thermal conformal blocks; see \eqref{diagonal_a_b}. When $b=0$, only even-spin blocks appear in the conformal block expansion of the four-point correlation function, whereas the odd-spin blocks serve as auxiliary objects needed to solve the recursion relations.

\subsection{Casimir equations}
\label{sec:Casimir_flat}
The conformal block satisfies the quadratic Casimir equation \cite{Dolan:2003hv}:
\be
\label{flat_Casimir_2}
\cD_2 G(z,\zb)=c_2 G(z,\zb)\,,
\qquad
c_2=\frac12\left[J(J+2\epsilon)+\dl_\phi(\dl_\phi-2-2\epsilon)\right]\,,
\ee
where the differential operator
\be
\label{flat_Casimir_operator_2}
\cD_2={} D_z+D_{\zb}
+2\epsilon\frac{z\zb}{z-\zb}
\left[(1-z)\partial_z-(1-\zb)\partial_{\zb}\right]\,,
\ee
is written in terms of
\be
\label{flat_hypergeometric_operator}
D_z=(1-z)z^2\partial_z^2-(a+1)z^2\partial_z\,,
\qquad
D_{\zb} = D_z\bigg|_{z\to \zb}\,.
\ee
To restrict the differential equation \eqref{flat_Casimir_2} to the diagonal $\zb=z$, we substitute the expansion \eqref{flat_diagonal_expansion} and retain the terms contributing at leading order in $\eta$. This yields
\be
\label{flat_diagonal_relation_2}
\left[
\frac12(1-\xi)\xi^2\frac{{\rm d}^2}{{\rm d}\xi^2}
-(1+a+\epsilon)\xi^2\frac{{\rm d}}{{\rm d}\xi}
-c_2
\right]f(\xi)
+(1+2\epsilon)(1-\xi)\xi^2 g(\xi)=0\,.
\ee
Thus, the quadratic Casimir equation mixes different orders in the diagonal expansion \eqref{flat_diagonal_expansion}. To obtain a closed differential equation for the diagonal conformal block $f(\xi)$, an additional relation is required. This constraint is naturally provided by a fourth-order differential equation obtained by combining the quadratic and quartic Casimir equations \cite{Dolan:2011dv}:
\be
\label{flat_Casimir_4}
\cD_4 G(z,\zb)=c_4 G(z,\zb)\,,
\qquad
c_4=J(J+2\epsilon)(\dl_\phi-1)(\dl_\phi-1-2\epsilon)\,,
\ee
where the differential operator is given by
\be
\label{flat_Casimir_operator_4}
\cD_4={}
\left(\frac{z\zb}{z-\zb}\right)^{2\epsilon}
(D_z-D_{\zb})
\left(\frac{z\zb}{z-\zb}\right)^{-2\epsilon}
(D_z-D_{\zb})\,.
\ee
The quartic Casimir equation \eqref{flat_Casimir_4} also mixes different orders in the diagonal expansion \eqref{flat_diagonal_expansion}:
\begin{align}
\label{flat_diagonal_relation_4}
&\hspace{-4mm}
\left[
\xi^2(1-\xi)\frac{{\rm d}}{{\rm d}\xi}
+(\epsilon-a-1)\xi^2-2\epsilon \xi
\right]
\left[
\frac12\xi(2-3\xi)\frac{{\rm d}^2}{{\rm d}\xi^2}
-2(a+1)\xi\frac{{\rm d}}{{\rm d}\xi}
\right]f(\xi) - \frac{c_4}{1+2\epsilon} f(\xi)
\nonumber\\
&+
\left[
\xi^2(1-\xi)\frac{{\rm d}}{{\rm d}\xi}
+(\epsilon-a-1)\xi^2-2\epsilon \xi
\right]
\left[
2\xi^2(1-\xi)\frac{{\rm d}}{{\rm d}\xi}
+2\xi-(2a+5)\xi^2
\right]g(\xi) = 0\,.
\end{align}
Solving \eqref{flat_diagonal_relation_2} algebraically for $g(\xi)$ and substituting the result into \eqref{flat_diagonal_relation_4}, we obtain the {\it diagonal Casimir equation} \cite{Hogervorst:2013kva}:
\be
\label{flat_diagonal_Casimir}
D_z^{(4,3)}f(z)=0\,,
\ee
where we have used the fact that $\xi \equiv z$ on the diagonal. The differential operator belongs to the following class:
\be
\label{Fuchs_operator}
D_\xi^{(n,j)}
={}(\xi-1)^j \xi^n\frac{{\rm d}^n}{{\rm d}\xi^n}
+\sum_{r=n-j+1}^{n-1}
(\xi-1)^{j-n+r}p_r(\xi)\xi^r\frac{{\rm d}^r}{{\rm d}\xi^r}
+\sum_{r=0}^{n-j}
p_r(\xi)\xi^r\frac{{\rm d}^r}{{\rm d}\xi^r}\,,
\ee
where the coefficients $p_r(\xi)$ are polynomials of degree
\be
\operatorname{deg} p_r(\xi) =
\begin{cases}
n-r\,, & r>n-j\,,
\\[4pt]
j\,, & r\leq n-j\,.
\end{cases}
\ee
For equation \eqref{flat_diagonal_Casimir}, the polynomial coefficients are given by
\begin{align}
\label{diagonal_polynomials_43}
p_3(z)={}&(4a-2\epsilon+7)z+4\epsilon-2\,,
\nonumber\\[4pt]
p_2(z)={}&(a-\epsilon+2)(5a-\epsilon+5)z^2
+2\left[c_2+(3a-\epsilon+3)(2\epsilon-1)\right]z
\nonumber\\
&+4\epsilon^2-2\epsilon-2c_2\,,
\nonumber\\[4pt]
p_1(z)={}&(2a+1)(a-\epsilon+2)(a-\epsilon+1)z^3
\nonumber\\
&+\left[c_2(4a-2\epsilon+1)
+2(2a+1)(a-\epsilon+1)(2\epsilon-1)\right]z^2
\nonumber\\
&+\left[2(2a+1)\epsilon(2\epsilon-1)
+c_2(-4a+6\epsilon+1)\right]z
-2c_2(2\epsilon+1)\,,
\nonumber\\[4pt]
p_0(z)={}&c_2(a-\epsilon)(2a-1)z^2
+\left[c_4+2c_2(a-1)(2\epsilon+1)\right]z
\nonumber\\
&-c_4+2c_2(2\epsilon+1)\,.
\end{align}
Here, $c_2$ and $c_4$ are given in \eqref{flat_Casimir_2} and \eqref{flat_Casimir_4}, respectively. Thus, the diagonal conformal block satisfies the fourth-order differential equation \eqref{flat_diagonal_Casimir}.

\paragraph{New variable.}
The key idea is to look for solutions of the form
\be
\label{diagonal_block_HOR_definition}
f_{\dl_\phi,J}(z)
=\frac{1}{(1-z)^a}\,
F_{\dl_\phi,J}(Z)\,,
\qquad
Z=\frac{z^2}{4(z-1)}\,.
\ee
Substituting \eqref{diagonal_block_HOR_definition} into \eqref{flat_diagonal_Casimir} yields an ODE for the rescaled function:
\be
\label{flat_diagonal_Casimir_Z}
D^{(4,2)}_Z F_{\dl_\phi,J}(Z) = 0\,.
\ee
The transformed operator still belongs to the class \eqref{Fuchs_operator}, with the following polynomial coefficients:
\begin{align}
\label{diagonal_polynomials_42}
p_3(Z)={}&(7-2\epsilon)Z+2\epsilon-4\,,
\nonumber\\[4pt]
p_2(Z)={}&(10-a^2-7\epsilon+\epsilon^2)Z^2
\nonumber\\
&
+\frac{c_2-23+2a^2+21\epsilon-4\epsilon^2}{2}Z
+\frac{9-2c_2-14\epsilon+4\epsilon^2}{4}\,,
\nonumber\\[4pt]
p_1(Z)={}&(\epsilon-1)(2a^2+\epsilon-2)Z^2
\nonumber\\
&+\frac{(1-2\epsilon)c_2
+2(-3+3a^2+6\epsilon-4a^2\epsilon-3\epsilon^2)}{4}Z
+\frac{\epsilon(2c_2+2\epsilon-1)}{4}\,,
\nonumber\\[4pt]
p_0(Z)={}&a^2\epsilon(1-\epsilon)Z^2
+\frac{\epsilon[c_2+2a^2(2\epsilon-1)]}{4}Z
+\frac{c_4-2(1+2\epsilon)c_2}{16}\,.
\end{align}

For $j<n$, the differential operators $D_\xi^{(n,j)}$ in \eqref{Fuchs_operator} are Fuchsian, with regular singular points at $\xi=0,1,\infty$. Solutions to $D^{(n,j)}_\xi f_r(\xi)=0$, $r=1,\ldots,n$, around these singular points are determined by the characteristic exponents
\be
\label{Exponents_def}
f_r(\xi)\sim \xi^{s_{0,r}}\,,\, \xi\to0\,,
\qquad
f_r(\xi)\sim (\xi-1)^{s_{1,r}}\,,\, \xi\to1\,,
\qquad
f_r(\xi)\sim \xi^{-s_{\infty,r}}\,,\,\xi\to\infty\,,
\ee
which are the roots of the corresponding indicial equations. These exponents are not independent, but instead satisfy the Fuchs relation
\be
\label{Fuchs_relation}
\sum_{r=1}^n (s_{0,r}+s_{1,r}+s_{\infty,r}) = \frac{n(n-1)}{2}\,.
\ee
For equation \eqref{flat_diagonal_Casimir_Z}, the exponents are expressed in terms of the quantum numbers of the operators involved:
\begingroup
\renewcommand{\arraystretch}{1.4}
\be
\label{flat_diagonal_exponents_4}
\begin{array}{c|c|c}
Z=0 & Z=1 & Z=\infty
\\ \hline
\frac{\dl_\phi}{2} & 0 & \phantom{-}a
\\
1+\epsilon-\frac{\dl_\phi}{2} & \frac12 & -a
\\
\epsilon+ \frac{1+J}{2} & 1 & -\epsilon
\\
\frac{1-J}{2} & \frac32 & 1-\epsilon
\end{array}
\ee
\endgroup
The Fuchs relation \eqref{Fuchs_relation} is manifestly satisfied.

For special values of the parameters, a subset of the characteristic exponents may itself satisfy the Fuchs relation for a lower-order equation with $n'<n$. This indicates a possible factorization of the differential operator:
\be
D^{(n,j)}_\xi = D^{(n-n',j-j')}_\xi D_{\xi}^{(n',j')} \,.
\ee
In other words, for particular values of $a$, $\epsilon$, $\dl_\phi$, and $J$, the diagonal conformal block can satisfy a differential equation $D_Z^{(n',j')}F(Z)=0$ of order $n'<4$. Such a reduction indeed occurs when the exchanged operator is a scalar.

\subsubsection{Scalar conformal block}
For $J=0$, the fourth-order operator in \eqref{flat_diagonal_Casimir_Z} factorizes as
\be
\label{diagonal_scalar_factorization}
\left.D_Z^{(4,2)}\right|_{J=0}
=\left[
(Z-1)Z\frac{{\rm d}}{{\rm d}Z}
+\epsilon+\frac12-\epsilon Z
\right]D_Z^{(3,1)}\,,
\ee
where the operator $D_Z^{(3,1)}$ belongs to the class \eqref{Fuchs_operator}, with the polynomial coefficients given by
\begin{align}
\label{diagonal_polynomials_31}
p_2(Z)={}&(3-\epsilon)Z+\epsilon-\frac32\,,
\nonumber\\[4pt]
p_1(Z)={}&(1-a^2-\epsilon)Z+\frac{c_2+\epsilon}{2}\,,
\nonumber\\[4pt]
p_0(Z)={}&a^2\epsilon Z-\frac{c_2}{4}\,,
\qquad
c_2=\frac12\dl_\phi(\dl_\phi-2-2\epsilon)\,.
\end{align}
Therefore, the scalar diagonal conformal block satisfies the third-order differential equation \cite{Hogervorst:2013kva}:
\be
\label{diagonal_scalar_equation}
D_Z^{(3,1)}F_{\dl_\phi,0}(Z)=0\,.
\ee
The characteristic exponents of this equation form the subset
\begingroup
\renewcommand{\arraystretch}{1.4}
\be
\label{flat_diagonal_exponents_3}
\begin{array}{c|c|c}
Z=0 & Z=1 & Z=\infty
\\ \hline
\frac{\dl_\phi}{2} & 0 & a
\\
1+\epsilon-\frac{\dl_\phi}{2} & \frac12 & -a
\\
\frac12 & 1 & -\epsilon
\end{array}
\ee
\endgroup
of the fourth-order exponents \eqref{flat_diagonal_exponents_4} and satisfy the Fuchs relation \eqref{Fuchs_relation} for $n=3$.

The third-order equation \eqref{diagonal_scalar_equation} is equivalent to the defining differential equation for a generalized hypergeometric function ${}_3F_2$; see \eqref{3F2_equation}. For general values of $\dl_\phi$, $\epsilon$, and $a$, it admits three linearly independent solutions around $Z=0$. The solution consistent with the asymptotic condition \eqref{diagonal_block_bry} is\footnote{Alternatively, the scalar conformal block can be found by directly evaluating the conformal integral in the diagonal kinematics; see \cite{Alkalaev:2026sha} for details.}
\be
\label{block_diagonal_scalar}
F_{\dl_\phi,0}(Z) =
(-4Z)^{\frac{\dl_\phi}{2}}
{}_3F_2
\left[
\begin{array}{c}
\frac{\dl_\phi}{2}-a\,,\;
\frac{\dl_\phi}{2}+a\,,\;
\frac{\dl_\phi}{2}-\epsilon
\\
\dl_\phi-\epsilon\,,\;
\frac{\dl_\phi+1}{2}
\end{array}
\Bigg|\, Z
\right]
\,.
\ee
Solving equation \eqref{flat_diagonal_Casimir_Z} in closed form for general $J>0$ is, however, far from straightforward. A more effective strategy is to use the recursion relations satisfied by the diagonal conformal blocks.

\subsection{Recursion relations and closed-form solutions}
\label{sec:recursion_flat}
Conformal blocks $G_{\dl_\phi,J}(z,\zb)$ satisfy various recursion relations \cite{Dolan:2011dv}, which can be systematically derived using the weight-shifting formalism \cite{Karateev:2017jgd, Karateev:2018oml}. Recall that we restrict our analysis to the case $b=0$ and are thus interested in relations connecting conformal blocks with different exchanged quantum numbers $(\dl_\phi,J)$ at fixed external dimensions. These relations can be restricted to the diagonal $\zb=z$, where they take a simplified form \cite{Hogervorst:2013kva}:
\begin{subequations}
\label{diagonal_recursions}
\begin{gather}
\begin{aligned}
\left(\frac{2}{z}-1\right)f_{\dl_\phi,J}(z)
={}&\frac{J+2\epsilon}{J+\epsilon}
\left[
f_{\dl_\phi-1,J+1}(z)
+t_{\dl_\phi}\,
\beta_{\dl_\phi,J}
f_{\dl_\phi+1,J+1}(z)
\right]
\\
&+\frac{J}{J+\epsilon}
\left[
f_{\dl_\phi-1,J-1}(z)
+t_{\dl_\phi}\,
\beta_{\td_\phi,J-2}
f_{\dl_\phi+1,J-1}(z)
\right]\,,
\end{aligned}
\label{diagonal_recursion_1}
\\[6pt]
\begin{aligned}
\left[(1-z)\frac{{\rm d}}{{\rm d}z}-a\right]{}&
f_{\dl_\phi,J}(z)
{}=\frac{J+2\epsilon}{2(J+\epsilon)}
\left[
(\dl_\phi-J)f_{\dl_\phi-1,J+1}(z)
\right.
\\[-2pt]
&\hspace{23mm}\left.
-t_{\dl_\phi}\,
\beta_{\dl_\phi,J}
\left(\dl_\phi+J-2-2\epsilon\right)
f_{\dl_\phi+1,J+1}(z)
\right]
\\
&+\frac{J}{2(J+\epsilon)}
\left[
\left(\dl_\phi+J+2\epsilon\right)
f_{\dl_\phi-1,J-1}(z)
\right.
\\[-2pt]
&\hspace{23mm}\left.
-t_{\dl_\phi}\,
\beta_{\td_\phi,J-2}
\left(\dl_\phi-J-2-4\epsilon\right)
f_{\dl_\phi+1,J-1}(z)
\right]\,,
\end{aligned}
\label{diagonal_recursion_2}
\\[6pt]
\begin{aligned}
(\dl_\phi-{}&1)
\left[
f_{\dl_\phi-1,J+1}(z)
-f_{\dl_\phi-1,J-1}(z)
\right]
\\
&=(\dl_\phi-1-2\epsilon)t_{\dl_\phi}
\left[
\beta_{\dl_\phi,J}f_{\dl_\phi+1,J+1}(z)
-\beta_{\td_\phi,J-2}f_{\dl_\phi+1,J-1}(z)
\right]\,.
\end{aligned}
\label{diagonal_recursion_3}
\end{gather}
\end{subequations}
Here, $\td_\phi = 2+2\epsilon - \dl_\phi$, and the coefficients are expressed in terms of
\be
\label{diagonal_recursion_coefficients}
t_{\dl_\phi}
=\frac{(\dl_\phi-2\epsilon)(\dl_\phi-1)}
{(\dl_\phi-\epsilon)(\dl_\phi-1-\epsilon)}\,,
\qquad
\beta_{\dl_\phi,J}
=\frac{(\dl_\phi+J+2a)(\dl_\phi+J-2a)}
{16(\dl_\phi+J-1)(\dl_\phi+J+1)}\,.
\ee
Equations \eqref{diagonal_recursions} relate five diagonal blocks with different exchanged spins and dimensions:
\be
\label{diagonal_recursions_set}
f_{\dl_\phi,J}\,,
\quad
f_{\dl_\phi-1,J+1}\,,
\quad
f_{\dl_\phi+1,J+1}\,,
\quad
f_{\dl_\phi-1,J-1}\,,
\quad
f_{\dl_\phi+1,J-1}\,.
\ee
Different combinations of \eqref{diagonal_recursions} can be formed to eliminate specific functions from the set \eqref{diagonal_recursions_set}. In particular, two useful combinations are

\begin{subequations}
\label{diagonal_recursions_combined}
\begin{gather}
\begin{aligned}
&\frac{\dl_\phi-1-2\epsilon}{\dl_\phi-1-\epsilon}
\left[
(\dl_\phi-2-2\epsilon)
\left(\frac{1}{z}-\frac12\right)
{}+(1-z)\frac{{\rm d}}{{\rm d}z}-a
\right]f_{\dl_\phi,J}(z)
\\[-2pt]
&\qquad=\frac{1}{J+\epsilon}
\Bigl[
J(\dl_\phi+J-1)f_{\dl_\phi-1,J-1}(z)
\\[-2pt]
&\hspace{25mm}
{}+(J+2\epsilon)(\dl_\phi-J-1-2\epsilon)
f_{\dl_\phi-1,J+1}(z)
\Bigr]\,,
\end{aligned}
\label{diagonal_recursion_combined_1}
\\[6pt]
\begin{aligned}
&\left[
(1-z)\frac{{\rm d}}{{\rm d}z}-a
{}+(J-1)\left(\frac{1}{z}-\frac12\right)
\right]f_{\dl_\phi,J}(z)
\\[-2pt]
&\qquad=(\dl_\phi+J-1)f_{\dl_\phi-1,J-1}(z)
\\[-2pt]
&\hspace{17mm}{}-
\frac{(\dl_\phi-1)(\frac{\dl_\phi}{2}-\epsilon)}
{(\dl_\phi-1-\epsilon)(\dl_\phi-\epsilon)}
\frac{(\frac{\dl_\phi-J}{2}-\epsilon)^2-a^2}
{2(\dl_\phi-J+1-2\epsilon)}
f_{\dl_\phi+1,J-1}(z)\,.
\end{aligned}
\label{diagonal_recursion_combined_2}
\end{gather}
\end{subequations}
Under the transformation \eqref{diagonal_block_HOR_definition}, the factors of $(\frac{1}{z}-\frac{1}{2})$ in \eqref{diagonal_recursions_combined} introduce square roots of $Z$ into the coefficients. To avoid this, it is convenient to rescale the even- and odd-spin conformal blocks in different ways:
\be
\label{diagonal_block_HOR_definition_even_odd}
\begin{split}
f_{\dl_\phi,2N}(z)
&=\frac{1}{(1-z)^a}\,
F_{\dl_\phi,2N}(Z)\,,
\\
f_{\dl_\phi,2N+1}(z)
&=\frac{1}{(1-z)^a}\left(\frac{1}{z}-\frac12\right)\,
F_{\dl_\phi,2N+1}(Z)\,.
\end{split}
\ee
Substituting \eqref{diagonal_block_HOR_definition_even_odd} into \eqref{diagonal_recursions_combined} and setting $J=2N$ so that the differential operators on the left-hand side act on the even-spin functions yields
\begin{subequations}
\label{diagonal_recursions_even_odd}
\begin{gather}
\begin{aligned}
&\frac{\dl_\phi-1-2\epsilon}{\dl_\phi-1-\epsilon}
(2N+\epsilon)
\left[
Z\frac{{\rm d}}{{\rm d}Z}
+\frac{\dl_\phi}{2}-1-\epsilon
\right]F_{\dl_\phi,2N}(Z)
\\[-2pt]
&\qquad=(\dl_\phi-2N-1-2\epsilon)(N+\epsilon)
F_{\dl_\phi-1,2N+1}(Z)
\\[-2pt]
&\hspace{26mm}{}+N(\dl_\phi+2N-1)
F_{\dl_\phi-1,2N-1}(Z)\,,
\end{aligned}
\label{diagonal_recursion_even_odd_1}
\\[6pt]
\begin{aligned}
&\left[
Z\frac{{\rm d}}{{\rm d}Z}+N-\frac12
\right]F_{\dl_\phi,2N}(Z)
\\[-2pt]
&\hspace{20mm}{}=\frac{\dl_\phi+2N-1}{2}
F_{\dl_\phi-1,2N-1}(Z)
\\[-2pt]
&\hspace{26mm}{}-
\frac{(\dl_\phi-1)(\frac{\dl_\phi}{2}-\epsilon)}
{(\dl_\phi-1-\epsilon)(\dl_\phi-\epsilon)}
\frac{(\frac{\dl_\phi}{2}-N-\epsilon)^2-a^2}
{4(\dl_\phi-2N+1-2\epsilon)}
F_{\dl_\phi+1,2N-1}(Z)\,.
\end{aligned}
\label{diagonal_recursion_even_odd_2}
\end{gather}
\end{subequations}

Equations \eqref{diagonal_recursions_even_odd} allow us to determine diagonal conformal blocks of arbitrary spin recursively, starting from the scalar block with $N=0$ \eqref{block_diagonal_scalar}. Although only even-spin blocks are relevant for the $b=0$ configuration considered here, the recursion nevertheless proceeds through intermediate odd-spin blocks. Closed-form solutions can be obtained using Mellin--Barnes integral techniques \cite{Hogervorst:2013kva}. Here, we present the expressions only for the even-spin conformal blocks of interest:
\be
\label{diagonal_block_HOR_even}
\begin{aligned}
F_{\dl_\phi,2N}(Z)
=\,&(-4Z)^{\frac{\dl_\phi}{2}}
\frac{
\Big(\frac{\dl_\phi+1}{2}\Big)_{N}
}{
\Big(\frac{\dl_\phi}{2}-a\Big)_{N}
\Big(\frac{\dl_\phi+1}{2}-N-\epsilon\Big)_{N}
}
\\
&\times
\sum_{r=0}^{N}
\binom{N}{r}
\frac{
\Big(a+\frac12\Big)_r
\Big(\epsilon+N\Big)_r
\Big(\frac{\dl_\phi}{2}-N-\epsilon-a\Big)_{N-r}
}{
\Big(\frac{\dl_\phi+1}{2}\Big)_r
}
\\[4pt]
&\qquad\times
{}_3F_2
\left[
\begin{array}{c}
\frac{\dl_\phi}{2}-\epsilon\,,\;
\frac{\dl_\phi}{2}-a\,,\;
\frac{\dl_\phi}{2}+a+r
\\
\dl_\phi-\epsilon\,,\;
\frac{\dl_\phi+1}{2}+r
\end{array}
\Bigg|\, Z
\right] \,.
\end{aligned}
\ee
Note that the representation \eqref{diagonal_block_HOR_even} is not unique. The generalized hypergeometric function ${}_3 F_{2}$ satisfies various contiguous relations \cite{NIST:DLMF}, which can be used to reorganize the expansion \eqref{diagonal_block_HOR_even} according to different guiding principles. For instance, one might wish to keep particular symmetries under parameter exchanges manifest. However, such manipulations are not straightforward, and the representation \eqref{diagonal_block_HOR_even} is well suited for our purposes.

\section{Thermal conformal blocks}
\label{sec:thermal_blocks}
Now, we apply the correspondence \eqref{flat_thermal_CPW_relation} to obtain a closed-form expression for the thermal conformal block with even external spin. Given the diagonal conformal block \eqref{diagonal_block_HOR_even} in terms of the generalized hypergeometric functions ${}_3 F_2$, we can apply the analytic continuation formula \eqref{3F2_continuation}. This produces three branches differing in their characteristic exponents, two of which correspond to the thermal conformal block and its shadow. The third, auxiliary branch cancels out when the diagonal block is combined with its shadow into the \fcpw \eqref{CPW_block_shadow}. Substituting the latter into \eqref{flat_thermal_CPW_relation} yields the {\tt t}CPW:
\be
\label{tcpw_block_shadow}
\Upsilon_{\dl}^{\dl_\phi, 2N }(q) = S_{\td}^{\dl,(\dl_\phi,2N)} \cF_{\dl}^{\dl_\phi,2N}(q) +  S_{\dl}^{\td,(\dl_\phi,2N)} \cF_{\td}^{\dl_\phi,2N}(q)\,,
\ee
where the coefficients are given by
\be
\label{S_external_spin}
S_{\dl_i}^{\dl_j,(\dl_\phi,J)} =
\pi^{d/2}
\Gamma\left[
\begin{array}{c c c }
\dl_i-\frac d2\,,\;
\frac{\td_i+\dl_{\phi}-\dl_j+J}{2}\,,\;
\frac{\td_i-\dl_{\phi}+\dl_j+J}{2}
\\
\td_i\,,\;
\frac{\dl_i+\dl_{\phi}-\dl_j+J}{2}\,,\;
\frac{\dl_i-\dl_{\phi}+\dl_j+J}{2}
\end{array}
\right]\,,
\quad
\td_i = d-\dl_i\,,
\ee
and the thermal conformal block reads
\be
\label{th_block_even_spin}
\begin{aligned}
&\cF_{\dl}^{\dl_\phi,2N}(q)
={}
\left(-\frac{Q}{4}\right)^{\dl}
\frac{
\Big(\frac{d+\dl_\phi}{2}-\dl\Big)_N
\Big(\frac{d+\td_\phi}{2}-\dl\Big)_N
}{
\Big(\dl-\frac{\dl_\phi}{2}\Big)_N
\Big(\dl-\frac{\td_\phi}{2}\Big)_N
}
\\[4pt]
&\times
\sum_{r=0}^{N}
\frac{
(-N)_r
(d-2\dl)_r
\Big(\frac{d}{2}-1+N\Big)_r
}{
r!\,
\Big(\frac{d+\dl_\phi}{2}-\dl\Big)_r
\Big(\frac{d+\td_\phi}{2}-\dl\Big)_r
}
\,
{}_3F_2
\left[
\begin{array}{c}
\dl-\frac{\td_\phi}{2}\,,\;
\dl-\frac{\dl_\phi}{2}\,,\;
\dl+\frac{1-d}{2}-r
\\
\dl\,,\;
1+2\dl-d-r
\end{array}
\Bigg|\, Q
\right] \,,
\end{aligned}
\ee
where
\be
\label{thermal_Q_0}
Q=-\frac{4q}{(1-q)^2}\,.
\ee
Thus, deriving the thermal conformal block reduces to manipulating hypergeometric series, which yields the explicit expression. We now fill in the intermediate steps and provide further details on this derivation.

\subsection{Closed-form expression from analytic continuation}
\label{sec:closed-form}
Recall that the \fcpw is a linear combination of the conformal and shadow blocks related by the substitution $\dl_\phi \to \td_\phi$ \eqref{CPW_block_shadow}. The diagonal conformal block is conveniently expressed in terms of the quadratic variable $Z$ \eqref{diagonal_block_HOR_definition}, so the \fcpw can be written as
\be
\label{CPW_diagonal_1}
\psi_{\dl_\phi,2N}^{a}(z) = \frac{1}{(1-z)^a}\left(S_{\td_\phi,2N}  F_{\dl_\phi,2N}(Z) + S^a_{\dl_\phi,2N} F_{\td_\phi,2N}(Z)\right)\,,
\quad
Z=\frac{z^2}{4(z-1)}\,,
\ee
where $a$ is given in \eqref{diagonal_a_b} and we use the shorthand
\be
\label{shadow_coefficient_S_notation}
S_{\td_\phi,J}^{\delta,\delta}\equiv
S_{\td_\phi,J}\,,
\qquad
S_{\dl_\phi,J}^{\dl,\td} \equiv
S_{\dl_\phi,J}^{a}\,.
\ee
The decomposition \eqref{CPW_diagonal_1} is valid around $z=1-q \to 0$, whereas formula \eqref{flat_thermal_CPW_relation} requires analytic continuation to the domain around $q\to0$. In this domain, the thermal conformal block obeys the asymptotic condition \eqref{th_block_bry}, which follows from the direct evaluation of matrix elements in the Verma module of the exchanged scalar $\cO$. It is convenient to introduce the variable
\be
\label{thermal_Q}
Q=Z^{-1} \big|_{z=1-q}=-\frac{4q}{(1-q)^2}\,,
\ee
which tends to zero as $q\to0$. Thus, our goal is to perform an analytic continuation of the diagonal conformal blocks from $1/Q$ to $Q$. Applying the analytic continuation formula \eqref{3F2_continuation} term by term to each ${}_3F_2$ function in \eqref{diagonal_block_HOR_even}, we decompose the diagonal block into three branches:
\be
\label{analytic_4}
F_{\dl_\phi,2N}\left(\frac{1}{Q}\right) = \sum_{i=1}^3 H_{i}(Q)\,,
\ee
which are given in \eqref{analytic_5} and characterized by their asymptotic behavior as $Q=1/Z\to0$:
\be
\label{analytic_6}
H_1(Q)\sim(-Q)^{-a}\,,
\qquad
H_2(Q)\sim(-Q)^a\,,
\qquad
H_3(Q)\sim(-Q)^{-\epsilon}\,.
\ee
After the manipulations of the hypergeometric series detailed in Appendix \bref{app:diagonal_continuation}, the functions on the right-hand side of \eqref{analytic_4} can be cast into the factorized form
\be
\label{H_general_form}
H_i(Q) = (-Q)^{\gamma_i} B_i \, \cE_i(Q)\,,
\qquad
i=1,2,3\,.
\ee
Here, $B_i$ are $Q$-independent products of $\Gamma$-functions given in \eqref{branch_1_B}, \eqref{branch_2_B}, and \eqref{branch_3_B}. The power series $\cE_i(Q)$ are given in \eqref{branch_1_E}, \eqref{branch_2_E}, and \eqref{branch_3_E}, and they are invariant under the shadow transformation of $\dl_\phi$:
\be
\label{E_symmetry}
\cE_i(Q)\big|_{\dl_\phi\to \td_\phi} = \cE_i(Q)\,,
\qquad
i=1,2,3\,.
\ee
The exponents $\gamma_i$, which reproduce the leading behavior \eqref{analytic_6}, are
\be
\label{H_exponents}
\gamma_1 = \dl-\frac d2\,,
\qquad
\gamma_2 = \frac d2 - \dl\,,
\qquad
\gamma_3 = 1-\frac d2\,.
\ee
Moreover, the first two branches are related by the shadow transformation of $\dl$:
\be
\label{H_symmetry}
H_2(Q) = H_1(Q)\big|_{\dl\to\td}\,.
\ee

The analytic continuation of the diagonal shadow conformal block is directly recovered from \eqref{analytic_4} by substituting $\dl_\phi \to \td_\phi$:
\be
\label{analytic_shadow_block}
F_{\td_\phi,2N}\left(\frac{1}{Q}\right) = \sum_{i=1}^3 \widetilde{H}_{i}(Q)\,,
\qquad
\widetilde{H}_{i}(Q) = H_i(Q)\big|_{\dl_\phi \to \td_\phi}\,.
\ee
Taking into account the symmetry property \eqref{E_symmetry}, we obtain
\be
\widetilde{H}_{i}(Q) = (-Q)^{\gamma_i} \widetilde{B}_i \, \cE_i(Q)\,,
\qquad
\widetilde{B}_{i} = B_i\big|_{\dl_\phi \to \td_\phi}\,,
\ee
where the exponents $\gamma_i$ coincide with those for $H_i(Q)$ in \eqref{H_exponents}.

Combining \eqref{analytic_4} and \eqref{analytic_shadow_block}, we can organize the analytically continued \fcpw \eqref{CPW_diagonal_1} as
\be
\label{CPW_diagonal_app}
\psi_{\dl_\phi,2N}^{a}(1-q,1-q) = q^{-a}\, \sum_{i=1}^3 (-Q)^{\gamma_i}
S_i \, \cE_i(Q)\,,
\ee
where the coefficients
\be
\label{S_def}
S_i = S_{\td_\phi,2N} B_i + S_{\dl_\phi,2N}^a \widetilde{B}_i\,,
\ee
are given in \eqref{S_branches}. Crucially, one of these coefficients vanishes:
\be
\label{third_branch_cancellation}
S_3 = 0\,.
\ee
Thus, the third branch, while present in the analytic continuation of a single diagonal conformal block, cancels out in the full conformal partial wave. The remaining two branches become the thermal conformal block and its shadow with respect to the dimension $\dl$, which was external in the flat-space configuration \eqref{diagonal_dimensions}.

Indeed, substituting \eqref{CPW_diagonal_app} into the general relation \eqref{flat_thermal_CPW_relation}, we obtain an explicit expression for the {\tt t}CPW:
\be
\label{tcpw_preliminary}
\Upsilon_{\dl}^{\dl_\phi,2N}(q) =
4^{\dl-\frac d2} S_1 \left(-\frac{Q}{4}\right)^{\dl}  \cE_1(Q)
+
4^{\frac d2 -\dl} S_2 \left(-\frac{Q}{4}\right)^{\td}  \cE_2(Q)\,,
\ee
where the power series are normalized as
\be
\label{E_normalization}
\cE_i(0) = 1\,,
\qquad
i=1,2\,.
\ee
Defining
\be
\label{th_block_E}
\cF_{\dl}^{\dl_\phi,2N}(q) \equiv \left(-\frac{Q}{4}\right)^{\dl}  \cE_1(Q)\,,
\ee
we see that it satisfies the asymptotic condition \eqref{th_block_bry}:
\be
\label{th_block_bry_2}
\cF_{\dl}^{\dl_\phi,2N}(q) =  q^{\dl}(1+O(q))\,,
\qquad
q\to0\,,
\ee
and is thus identified as the thermal conformal block, encoding the propagation of a scalar operator of dimension $\dl$ in the thermal correlation function of a spin $J=2N$ operator of dimension $\dl_\phi$. Substituting \eqref{branch_1_E} into \eqref{th_block_E}, we obtain the explicit expression \eqref{th_block_even_spin}. By virtue of \eqref{H_symmetry}, the second term in \eqref{tcpw_preliminary}, including its relative coefficient, is related to the first one via the transformation $\dl \to \td$, and is therefore identified as the shadow thermal conformal block.

The coefficients in \eqref{tcpw_preliminary} can be written in terms of the function \eqref{S_external_spin}:
\be
\label{S_12_redefinition}
4^{\dl-\frac d2} S_1 \equiv S_{\td}^{\dl,(\dl_\phi,2N)}\,,
\qquad
4^{\frac d2 -\dl} S_2 \equiv S_{\dl}^{\td,(\dl_\phi,2N)}\,.
\ee
Combining \eqref{th_block_E} and \eqref{S_12_redefinition}, we see that the \tcpw \eqref{tcpw_preliminary} takes the form \eqref{tcpw_block_shadow}.

Note that, if needed, the odd-spin thermal blocks can be derived analogously, since closed-form solutions for the corresponding diagonal conformal blocks are also available \cite{Hogervorst:2013kva}.

\paragraph{Properties.}
Let us now list several key properties of the thermal conformal block \eqref{th_block_even_spin}. First, as seen from \eqref{th_block_E}, it depends on the thermal parameter $q$ exclusively through the quadratic variable \eqref{thermal_Q}:
\be
\label{th_block_hat}
\cF(q) \equiv \widehat{\cF}(Q)\,.
\ee
Second, for $N=0$, \eqref{th_block_even_spin} yields
\be
\label{th_block_scalar}
\cF_{\dl}^{\dl_\phi,0}(q) =
\left(-\frac{Q}{4}\right)^{\dl}
{}_3F_2
\left[
\begin{array}{c}
\dl-\frac{\dl_\phi}{2}\,,\ \dl-\frac{\td_\phi}{2}\,,\ \dl+\frac{1-d}{2} \\
\dl\,,\ 1+2\dl-d
\end{array}
\Bigg|\, Q
\right]\,,
\ee
which agrees with the thermal scalar conformal block previously obtained in the literature \cite{Gobeil:2018fzy, Alkalaev:2026sha}. Next, \eqref{th_block_even_spin} is manifestly invariant under the shadow transformation of the external dimension:
\be
\label{external_symmetry}
\dl_\phi \longleftrightarrow \td_\phi \,.
\ee
For general values of the parameters $\dl_\phi$, $N$, and $\dl$, the high-temperature expansion of the thermal conformal block \eqref{th_block_even_spin} can be derived using the same analytic continuation formula \eqref{3F2_continuation} for the generalized hypergeometric function ${}_3 F_2$ as was applied to the diagonal conformal block. There are three possible asymptotic behaviors:
\be
\cF_{\dl}^{\dl_\phi,2N}(q) \sim \beta^{-\text{max}(\dl_\phi,\td_\phi,d-1)}\,,
\qquad
\beta \to 0\,.
\ee
The non-zero spin of the external operator does not affect these high-temperature asymptotics, which therefore coincide with those of the scalar conformal block \eqref{th_block_scalar}. For the latter, the asymptotic behavior has been previously discussed in the literature \cite{Gobeil:2018fzy, Iliesiu:2018fao,Alkalaev:2024jxh}.

Finally, for specific values of $\dl_\phi$, $N$, and $\dl$, the thermal conformal block \eqref{th_block_even_spin} can simplify. In particular, this occurs when the external operator is the stress tensor, for which $\dl_\phi = d$, i.e., $\td_\phi=0$. In this case, one upper parameter of each ${}_3F_2$ function in \eqref{th_block_even_spin} cancels against a lower parameter, reducing each term to a Gauss hypergeometric function ${}_2F_1$. When $N=1$, the expression \eqref{th_block_even_spin} reduces to a sum of two ${}_2F_1$ terms. Applying the reduction formula \eqref{2f1_reduction_1} to each term yields
\be
\label{stress_tensor_block}
\cF_{\dl}^{d,2}(q)
=
\frac{q^{\dl}}{(1-q)^{d+1}}
\left(1+\frac{d-\dl}{\dl}\,q\right)
\,.
\ee
This is the thermal conformal block encoding the scalar contribution to the one-point function of the stress tensor.

\subsection{Thermal Casimir equations}
\label{sec:Casimir_thermal}
To compute thermal conformal blocks, it is not necessary to have explicit expressions for the flat-space conformal blocks. Instead, we can work directly with the diagonal Casimir equations and recursion relations, which map to the thermal setting via a simple change of variables. In this section, we start with the former and derive the thermal Casimir equations.\footnote{Unlike in the previous Section, in what follows we keep $J$ arbitrary. Consequently, the resulting thermal Casimir equations apply to both even- and odd-spin conformal blocks.
}

The diagonal Casimir equation \eqref{flat_diagonal_Casimir_Z} is a Fuchsian fourth-order ODE with regular singular points at $Z = 0,1,\infty$. Around each singular point, there are four linearly independent solutions determined by the characteristic exponents \eqref{Exponents_def}, which are summarized in \eqref{flat_diagonal_exponents_4}. The diagonal conformal block $F(Z)$ is the solution around $Z=0$ consistent with the asymptotic condition \eqref{diagonal_block_bry}.

The thermal conformal block, which is related to the diagonal block via analytic continuation, solves the same ODE \eqref{flat_diagonal_Casimir_Z} around the singular point $Z=\infty$, subject to the asymptotic condition \eqref{th_block_bry_2}. It is convenient to change variables to $Q = 1/Z$ \eqref{thermal_Q}, so that the thermal conformal block becomes a solution around $Q = 0$. Furthermore, we normalize the characteristic exponent of the thermal conformal block to $\dl$ by rescaling the function in \eqref{flat_diagonal_Casimir_Z} as
\be
\label{th_rescaling_Casimir}
F(Z) \longrightarrow \left(-\frac{Q}{4}\right)^{-\frac d2} \widehat{\cF}(Q)\,,
\ee
where $\widehat{\cF}(Q)$ is related to the thermal conformal block via \eqref{th_block_hat}. The prefactor in \eqref{th_rescaling_Casimir} accounts for the relative power between the diagonal and thermal conformal blocks; see \eqref{analytic_4} and \eqref{th_block_E}.

Substituting \eqref{th_rescaling_Casimir} into \eqref{flat_diagonal_Casimir_Z}, we obtain the {\it thermal Casimir equation}:
\be
\label{th_Casimir_4}
D^{(4,2)}_Q \widehat{\cF}(Q) = 0 \,,
\ee
where the fourth-order differential operator $D^{(4,2)}_Q$ is of the form \eqref{Fuchs_operator}, with the polynomial coefficients given by
\begin{align}
\label{th_polynomials_42}
p_3(Q)={}&
(6-d)Q+d-3\,,
\nonumber\\[4pt]
p_2(Q)={}&
\left(d^2-11d+27-2c_2\right)\frac{Q^2}{4}
+
\left[
2c_2-d^2+11d-24+4m^2
\right]\frac{Q}{4}
-m^2\,,
\nonumber\\[4pt]
p_1(Q)={}&
(d-2)\left(2c_2+d-3\right)\frac{Q^2}{8}
-
\left[
6m^2+(d-1)c_2
\right]\frac{Q}{4}
+2m^2\,,
\nonumber\\[4pt]
p_0(Q)={}&
\left[
c_4-2(d-1)c_2
\right]\frac{Q^2}{16}
+
\left[
(d-1)c_2+6m^2
\right]\frac{Q}{4}
-2m^2\,,
\end{align}
where  $m^2=\dl(\dl-d)$ and
\be
\begin{aligned}
c_2&=
\frac12
\left[
J(J+d-2)
+
\dl_\phi(\dl_\phi-d)
\right]\,,
\\[4pt]
c_4&=
J(J+d-2)
(\dl_\phi-1)
(\dl_\phi-d+1)\,.
\end{aligned}
\ee

The characteristic exponents of the equation \eqref{th_Casimir_4}, found as solutions to the indicial equations, are given by
\begingroup
\renewcommand{\arraystretch}{1.2}
\setlength{\extrarowheight}{4pt}
\be
\label{th_exponents_4}
\begin{array}{c|c|c}
Q=0 & Q=1 & Q=\infty
\\ \hline
\dl & 0 & -\frac{\td_\phi}{2}
\\
\td & \frac12 & -\frac{\dl_\phi}{2}
\\
1 & 1 & \frac{1-d-J}{2}
\\
2 & \frac32 &  \phantom{-}\frac{J-1}{2}
\end{array}
\ee
\endgroup
They satisfy the Fuchs relation \eqref{Fuchs_relation}. Around $Q=0$, the exponents in the first two rows correspond to the thermal conformal block and its shadow, respectively, while the remaining two rows correspond to auxiliary solutions.

When the external operator in the thermal one-point function is a scalar, i.e., $J=0$, the fourth-order operator in \eqref{th_Casimir_4} factorizes as
\be
\left.D^{(4,2)}_Q\right|_{J=0}
=
\left[
(Q-1)Q\frac{{\rm d}}{{\rm d}Q}
+2-\frac32Q
\right]
D^{(3,1)}_Q \,,
\ee
where the third-order operator $D^{(3,1)}_Q$ of the form \eqref{Fuchs_operator} has the polynomial coefficients
\begin{align}
\label{th_polynomials_31}
p_2(Q)={}& (7-2d)
\frac{Q}{2}+d-2\,,
\nonumber\\[4pt]
p_1(Q)={}&
((d-2)(d-3)-2c_2)\frac{Q}{4}
+m^2\,,
\nonumber\\[4pt]
p_0(Q)={}&
c_2(d-1)\frac{Q}{4}
-m^2\,,
\qquad
c_2=\frac12\dl_\phi(\dl_\phi-d)\,.
\end{align}

Thus, the scalar thermal conformal block satisfies the third-order ODE \cite{Alkalaev:2026sha}:
\be
\label{th_Casimir_3}
D^{(3,1)}_Q \widehat{\cF}(Q) = 0 \,.
\ee
Alternatively, we can derive this equation by substituting \eqref{th_rescaling_Casimir} into the scalar diagonal Casimir equation \eqref{diagonal_scalar_equation}. The characteristic exponents of \eqref{th_Casimir_3} are given by
\begingroup
\renewcommand{\arraystretch}{1.2}
\setlength{\extrarowheight}{4pt}
\be
\label{th_exponents_3}
\begin{array}{c|c|c}
Q=0 & Q=1 & Q=\infty
\\ \hline
\dl & 0 & -\frac{\td_\phi}{2}
\\
\td & \frac12 & -\frac{\dl_\phi}{2}
\\
1 & 1 & \phantom{-}\frac{1-d}{2}
\end{array}
\ee
\endgroup
These form a subset of the exponents in \eqref{th_exponents_4} and satisfy the Fuchs relation \eqref{Fuchs_relation} for $n=3$.

Equation \eqref{th_Casimir_3} is equivalent to the defining differential equation for the generalized hypergeometric function ${}_3F_2$ \eqref{3F2_equation}. The scalar thermal conformal block \eqref{th_block_scalar} corresponds to the solution associated with the exponent in the first row of \eqref{th_exponents_3} around $Q=0$, and is therefore consistent with the asymptotic condition \eqref{th_block_bry_2}.

\subsection{Recursion relations for thermal conformal blocks}
\label{sec:recursion_thermal}
Let us now derive the recursion relations satisfied by the thermal conformal blocks. Just like the thermal Casimir equations, these are obtained from their diagonal counterparts via a simple change of variables.

The diagonal conformal block $f(z)$ satisfies the recursion relations \eqref{diagonal_recursions}, which, upon changing to the quadratic variable $Z$, can be reorganized into \eqref{diagonal_recursions_even_odd}. Substituting \eqref{th_rescaling_Casimir} into \eqref{diagonal_recursions_even_odd} yields recursion relations for the function $\widehat{\cF}(Q)$, though the resulting solution is not normalized according to \eqref{th_block_bry_2}. Instead, an additional prefactor appears, which can be absorbed by refining the rescaling \eqref{th_rescaling_Casimir} as
\be
\label{th_rescaling_recursion}
F(Z) \longrightarrow \left(-\frac{Q}{4}\right)^{-\frac d2} B_1 \widehat{\cF}(Q)\,,
\ee
where $B_1$ is given in \eqref{branch_1_B} and arises as the coefficient multiplying the thermal conformal block in the analytic continuation of the diagonal conformal block \eqref{analytic_4}.

Using \eqref{th_rescaling_recursion} in \eqref{diagonal_recursions_even_odd} yields the following recursion relations:
\begin{subequations}
\label{thermal_recursions}
\begin{gather}
\begin{aligned}
&
\left(
2N+\frac d2-1
\right)
\left(
\frac{\dl_\phi}{2}
-
Q\frac{{\rm d}}{{\rm d}Q}
\right)
\widehat{\cF}_{\dl}^{\dl_\phi,2N}(Q)
\\
&\qquad=
\left(
N+\frac d2-1
\right)
\left(
\frac{\dl_\phi}{2}-N-\dl
\right)
\widehat{\cF}_{\dl}^{\dl_\phi-1,2N+1}(Q)
\\
&\hspace{20mm}{}
+
N
\left(
\frac{\dl_\phi+d}{2}+N-\dl-1
\right)
\widehat{\cF}_{\dl}^{\dl_\phi-1,2N-1}(Q)\,,
\end{aligned}
\label{thermal_recursion_1}
\\[8pt]
\begin{aligned}
&
\left(
N+\frac{d-1}{2}
-
Q\frac{{\rm d}}{{\rm d}Q}
\right)
\widehat{\cF}_{\dl}^{\dl_\phi,2N}(Q)
\\
&\qquad=
\frac{\dl_\phi-d+1}
     {2\dl_\phi-d}
\left(
\frac{\dl_\phi+d}{2}+N-\dl-1
\right)
\widehat{\cF}_{\dl}^{\dl_\phi-1,2N-1}(Q)
\\
&\hspace{20mm}{}
-
\frac{\dl_\phi-1}
     {2\dl_\phi-d}
\left(
\frac{\dl_\phi}{2}+\dl-N-d+1
\right)
\widehat{\cF}_{\dl}^{\dl_\phi+1,2N-1}(Q)\,.
\end{aligned}
\label{thermal_recursion_2}
\end{gather}
\end{subequations}

Unlike $\widehat{\cF}_{\dl}^{\dl_\phi,2N}(Q)$, the odd-spin function $\widehat{\cF}_{\dl}^{\dl_\phi,2N+1}(Q)$ is not itself a thermal conformal block. Recall that the diagonal recursion relations \eqref{diagonal_recursions_even_odd} were derived under the condition that even- and odd-spin conformal blocks are rescaled according to different prescriptions when passing from $z$ to the quadratic variable $Z$ \eqref{diagonal_block_HOR_definition_even_odd}. After analytic continuation, this leads to an additional $q$-dependent prefactor for the odd-spin thermal conformal blocks:\footnote{Note that for $0<q<1$, which holds in the physically relevant inverse temperature range $\beta \in (0,\infty)$, the prefactor entering the odd-spin thermal block can be expressed in terms of the quadratic variable \eqref{thermal_Q} as $(1+q)/(1-q) = \sqrt{1-Q}$. Hence, both even- and odd-spin thermal blocks depend on the thermal parameter exclusively through the quadratic variable $Q$ \eqref{th_block_hat}.}
\be
\label{th_rescaling_even_odd}
\cF_\dl^{\dl_\phi,2N}(q)
=\,
\widehat{\cF}_{\dl}^{\dl_\phi,2N}(Q)\,,
\qquad
\cF_\dl^{\dl_\phi,2N+1}(q)
=\,\frac{1+q}{1-q}\,
\widehat{\cF}_{\dl}^{\dl_\phi,2N+1}(Q)\,.
\ee
Given these relations, the recursion relations \eqref{thermal_recursions} allow us to successively determine the thermal conformal blocks for arbitrary external spin $J$, starting from the scalar block \eqref{th_block_scalar}. Recall that the scalar sector contributes to thermal one-point functions only when the external spin is even. Thus, although only the even-spin thermal blocks are relevant, solving the recursion relations inevitably requires computing the odd-spin blocks at intermediate steps, so they effectively serve as auxiliary objects in this procedure.

\subsubsection{Spin-$1$ thermal conformal block}
The thermal conformal block with an external spin-$1$ operator and an exchanged scalar was first evaluated in $d=3$ in \cite{Buric:2024kxo} using the weight-shifting formalism.\footnote{In \cite{Buric:2024kxo}, the authors worked at non-zero chemical potential. Beyond $J=1$, the action of the weight-shifting operators and the limit of zero chemical potential do not commute, preventing the calculation of higher-spin thermal blocks via this method.}
Let us make contact with this result by solving the recursion relations \eqref{thermal_recursions}.

For $N=0$, the first relation in \eqref{thermal_recursions} combined with \eqref{th_rescaling_even_odd} yields the spin-$1$ thermal conformal block:
\be
\label{thermal_block_spin_1}
\begin{aligned}
\cF_\dl^{\dl_\phi,1}(q)
={}&
\frac{1+q}{1-q}
\left(-\frac{Q}{4}\right)^\dl
{}_3F_2
\left[
\begin{array}{c}
\dl+\frac{1-\dl_\phi}{2}\,,\;
\dl+\frac{1-\td_\phi}{2}\,,\;
\dl+\frac{1-d}{2}
\\
\dl\,,\;
1+2\dl-d
\end{array}
\Bigg|\,Q
\right]\,.
\end{aligned}
\ee
In deriving this expression, we have used the identity \eqref{3F2_derivative_shift} for the generalized hypergeometric function.

Now we set $d=3$. Using the contiguous relation \eqref{3F2_contiguous_reduction}, we split \eqref{thermal_block_spin_1} into two terms:
\be
\label{thermal_block_spin_1_d3}
\begin{aligned}
\cF_\dl^{\dl_\phi,1}(q)
={}&
\frac{1+q}{1-q}
\left(-\frac{Q}{4}\right)^\dl
\Bigg(
\frac{1-\dl_\phi}{2\dl-\dl_\phi-1}
{}_3F_2
\left[
\begin{array}{c}
\dl-\frac{\dl_\phi+1}{2}\,,\;
\dl+\frac{\dl_\phi-2}{2}\,,\;
\dl-1
\\
\dl\,,\;
2\dl-2
\end{array}
\Bigg|\,Q
\right]
\\[4pt]
&\hspace{21mm}{}
+
\frac{2(\dl-1)}{2\dl-\dl_\phi-1}
{}_2F_1
\left[
\begin{array}{c}
\dl-\frac{\dl_\phi+1}{2}\,,\;
\dl+\frac{\dl_\phi-2}{2}
\\
2\dl-2
\end{array}
\Bigg|\,Q
\right]
\Bigg)\,.
\end{aligned}
\ee
The first term here is precisely the scalar thermal conformal block \eqref{th_block_scalar} with a shifted external dimension:
\be
\label{thermal_block_spin_1_d3_Buric}
\begin{aligned}
\cF_\dl^{\dl_\phi,1}(q)
={}&
\frac{1+q}{1-q}
\Bigg(
\frac{1-\dl_\phi}{2\dl-\dl_\phi-1}
\cF_\dl^{\dl_\phi+1,0}(q)
\\
&\hspace{14mm}{}
+
\frac{2(\dl-1)}{2\dl-\dl_\phi-1}
\left(-\frac{Q}{4}\right)^\dl
{}_2F_1
\left[
\begin{array}{c}
\dl-\frac{\dl_\phi+1}{2}\,,\;
\dl+\frac{\dl_\phi-2}{2}
\\
2\dl-2
\end{array}
\Bigg|\,Q
\right]
\Bigg)\,.
\end{aligned}
\ee
This result agrees with \cite{Buric:2024kxo} (see eq.~(4.17) therein).

In this subsection, we have seen an explicit illustration of the remarks made below \eqref{diagonal_block_HOR_even}. The existence of contiguous relations for hypergeometric functions allows for multiple equivalent representations of the same conformal block. Some of these representations may be more convenient, for example, because they involve fewer terms. In particular, the spin-$1$ thermal block obtained from the recursion relations is given by a single hypergeometric function \eqref{thermal_block_spin_1}. On the other hand, applying weight-shifting operators to the scalar seed \eqref{th_block_scalar} yields a two-term expression \eqref{thermal_block_spin_1_d3_Buric}, at least in $d=3$. The transition between these two representations is achieved via contiguous relations and can be interpreted as a change of basis in the solution space of the recursion relations \eqref{thermal_recursions}, or, equivalently, of the thermal Casimir equations \eqref{th_Casimir_4}.

\section{Discussion}
\label{sec:discussion}
In this work, we have demonstrated that the correspondence between conformal partial waves on different backgrounds proposed in \cite{Alkalaev:2026sha} can be turned into a practical method for computing conformal blocks on $S^1_\beta\times S^{d-1}$. The central result is the closed-form expression \eqref{th_block_even_spin} for the thermal conformal block with scalar exchange and an external STT operator of spin $J=2N$. For arbitrary spacetime dimension and general conformal dimensions, it is given by an $(N+1)$-term linear combination of generalized hypergeometric functions ${}_3F_2$. This expression arises as one of the branches in the analytic continuation of the diagonal flat-space conformal block evaluated in a specific operator configuration \eqref{diagonal_dimensions}, chosen such that the external and exchanged operators swap roles when passing from $\RR^d$ to  $S^1_\beta\times S^{d-1}$.

While the derivation of \eqref{th_block_even_spin} proceeded through the analytic continuation of the known expression for the diagonal conformal block \cite{Hogervorst:2013kva}, finding the latter in closed form is not a necessary step for calculating conformal blocks on $S^1_\beta\times S^{d-1}$. Instead, we can directly analyze the thermal Casimir equations or recursion relations (in the external spin at fixed exchanged dimension), which follow from their diagonal counterparts via a simple change of variables. In particular, the thermal Casimir equation, which is inaccessible by standard methods, is a fourth-order ODE for general $J$ \eqref{th_Casimir_4} that reduces to third order at $J=0$ \eqref{th_Casimir_3}.

The correspondence between conformal partial waves provides a way to bypass technical difficulties specific to one background by using better-understood objects on another. Exploring its generalizations is therefore a natural step toward developing a systematic framework for extracting CFT data from consistency conditions on $\cylS$. Extending the correspondence to one-point thermal conformal blocks with spinning exchange is natural: by interchanging the external and exchanged representations, the correspondence maps these thermal blocks to flat-space blocks with spinning external operators. The latter can be generated from a finite set of seed conformal blocks using differential \cite{Costa:2011mg, Costa:2011dw,CastedoEcheverri:2015mkz} or weight-shifting operators \cite{Karateev:2017jgd, Karateev:2018oml}. It would be important to derive the diagonal reduction of these operators and identify the corresponding thermal seeds.

For multipoint thermal conformal blocks, interchanging the external and exchanged operators establishes a direct parallel with the logic of the multipoint bootstrap \cite{Bercini:2020msp,Antunes:2021kmm, Poland:2023vpn, Poland:2023bny} and indicates which thermal blocks should be analyzed first. In particular, two-point thermal blocks with spinning external operators and scalar exchange map to multipoint flat-space blocks with external scalars and spinning exchange, which have in turn been extensively studied \cite{Parikh:2019ygo, Parikh:2019dvm,Fortin:2019zkm, Jepsen:2019svc, Fortin:2020yjz,Hoback:2020pgj, Buric:2020dyz,Buric:2021ywo,Buric:2021ttm,Buric:2021kgy, Poland:2021xjs, Fortin:2022grf}. The correspondence therefore identifies thermal two-point functions with spinning external operators and scalar exchange as a natural starting point for analyzing the KMS conditions on $\cylS$. A promising testing ground here would be CFT${}_2$ at large central charge, where multipoint global conformal blocks are known both on the plane \cite{Alkalaev:2015fbw, Rosenhaus:2018zqn, Fortin:2020zxw, Alkalaev:2023axo, Fortin:2023xqq, Ammon:2024axd} and on the torus \cite{Hadasz:2009db, Kraus:2017ezw, Alkalaev:2022kal, Alkalaev:2023evp}.

\vspace{3mm}
\noindent \textbf{Acknowledgements.} I am very grateful to Konstantin Alkalaev for encouragement, numerous discussions, and careful reading of the draft. I would also like to thank Alexander Nikolaev for introducing me to AI tools. In particular, I have benefited from using OpenAI's ChatGPT for assistance with calculations and polishing the text. I take full responsibility for the content of the paper. The work was supported by the Russian Science Foundation grant 26-22-00314.

\appendix

\section{Generalized hypergeometric functions}
\label{app:functions}
In this Appendix, we collect several formulas from \cite{Bateman:100233, AndrewsAskeyRoy1999, NIST:DLMF}.

\paragraph{$\Gamma$-functions and Pochhammer symbols.} The following notation for $\Gamma$-functions is used in the text:
\be
\label{gammas}
\Gamma
\left[
\begin{array}{l l}
a_1, \ldots, a_n \\
b_1, \ldots, b_m
\end{array}
\right] = \frac{\Gamma(a_1, \ldots, a_n)}{\Gamma(b_1, \ldots, b_m)}\,, \qquad \Gamma(a_1, \ldots, a_n) = \prod_{i=1}^{n} \Gamma(a_i)\,.
\ee
We shall use the following identities.
\begin{align}
\label{gamma_reflection}
&\Gamma(1-\alpha\,, \alpha) = \frac{\pi}{\sin(\pi \alpha)}\,,\\
\label{gamma_duplication}
&\Gamma\left(\alpha\,, \alpha+\frac12\right) = 2^{1-2\alpha}\, \pi^{\frac12}\, \Gamma (2\alpha)\,,\\
\label{gamma_1}
&\Gamma
\left[
\begin{array}{c c}
\alpha-K \\
\alpha
\end{array}
\right]
=
(-)^K \,
\Gamma
\left[
\begin{array}{c c}
1-\alpha \\
1-\alpha + K
\end{array}
\right]\,,
\qquad
K \in \mathbb{Z}\,.
\end{align}
Coefficients of hypergeometric-type series are written in terms of the Pochhammer symbol:
\be
\label{Pochhammer}
(\alpha)_K = \frac{\Gamma(\alpha+K)}{\Gamma(\alpha)}\,,
\qquad
K \in \ZZ\,.
\ee
The Pochhammer symbol satisfies the multiplication formula
\be
\label{Pochhammer_duplication}
(\alpha)_M(\alpha+M)_K=(\alpha)_K(\alpha+K)_M\,.
\ee
Equation \eqref{gamma_1} implies the following identities:
\begin{align}
\label{Pochhammer_1}
&(\alpha)_{-K} = (-1)^{K} \frac{1}{(1-\alpha)_K}\,,\\
\label{Pochhammer_reverse_shift}
&(\alpha)_{N-r}
=
(-1)^r\,
\frac{(\alpha)_N}{(1-\alpha-N)_r}\,,
\qquad
0\leq r\leq N\,,\\
\label{Pochhammer_2}
&(1-\alpha-N)_N=(-1)^N(\alpha)_N \,.
\end{align}
From \eqref{Pochhammer_reverse_shift}, it follows that the binomial coefficient can be written as
\be
\label{Pochhammer_binomial}
\binom{N}{r} = (-1)^{r} \frac{(-N)_r}{r!}\,,
\qquad
0\leq r\leq N\,.
\ee

\paragraph{Definition.} The generalized hypergeometric function ${}_{P+1}F_P$ is defined by the power series
\be
\label{PFQ_def}
{}_{P+1}F_P
\left[
\begin{array}{c}
\alpha_1,\ \ldots \ \alpha_{P+1} \\
\beta_1,\ \ldots \ \beta_{P}
\end{array}
\Bigg|\, \xi
\right]
=
\sum_{n=0}^{\infty}
\frac{(\alpha_1)_n \ldots (\alpha_{P+1})_n}
{(\beta_1)_n \ldots (\beta_P)_n}\,
\frac{\xi^n}{n!}\,,
\ee
For general values of the parameters, this series converges for $|\xi|<1$.

\paragraph{Differential equations.} For $P=2$, the function \eqref{PFQ_def} satisfies a third-order differential equation. In terms of the Euler operator $\theta = \xi\, d/d\xi$, it takes the form
\be
\label{3F2_equation}
\Big[
\theta(\theta+\beta_1-1)(\theta+\beta_2-1)
-
\xi(\theta+\alpha_1)(\theta+\alpha_2)(\theta+\alpha_3)
\Big]\,
{}_3F_2
\left[
\begin{array}{c}
\alpha_1,\ \alpha_2,\ \alpha_3 \\
\beta_1,\ \beta_2
\end{array}
\Bigg|\, \xi
\right]
=0\,.
\ee
Near $\xi=0$, this equation admits three linearly independent solutions for general values of the parameters.

\paragraph{Contiguous relations.} We need the following relations:
\be
\label{3F2_derivative_shift}
\left(\theta+\alpha_1\right)
{}_3F_2
\left[
\begin{array}{c}
\alpha_1,\ \alpha_2,\ \alpha_3
\\
\beta_1,\ \beta_2
\end{array}
\Bigg|\,\xi
\right]
=
\alpha_1\,
{}_3F_2
\left[
\begin{array}{c}
\alpha_1+1,\ \alpha_2,\ \alpha_3
\\
\beta_1,\ \beta_2
\end{array}
\Bigg|\,\xi
\right]\,,
\ee
\be
\label{3F2_contiguous_reduction}
{}_3F_2
\left[
\begin{array}{c}
\alpha_1,\ \alpha_2+1,\ \alpha_3
\\
\alpha_1+1,\ \beta_1
\end{array}
\Bigg|\,\xi
\right]
=
\frac{\alpha_2-\alpha_1}{\alpha_2}
{}_3F_2
\left[
\begin{array}{c}
\alpha_1,\ \alpha_2,\ \alpha_3
\\
\alpha_1+1,\ \beta_1
\end{array}
\Bigg|\,\xi
\right]
+
\frac{\alpha_1}{\alpha_2}
{}_2F_1
\left[
\begin{array}{c}
\alpha_2,\ \alpha_3
\\
\beta_1
\end{array}
\Bigg|\,\xi
\right]\,.
\ee

\paragraph{Reduction formula.}
For $P=1$, \eqref{PFQ_def} defines the Gauss hypergeometric function. It satisfies the reduction formula:
\be
\label{2f1_reduction_1}
{}_2F_1
\left[
\begin{array}{c}
\alpha,\ \alpha-\frac12 \\
2\alpha
\end{array}
\Bigg|\, \xi
\right]
= \left(\frac12 + \frac12 \sqrt{1-\xi}\right)^{1-2\alpha}\,.
\ee

\paragraph{Terminating series.} When one of the upper parameters in \eqref{PFQ_def} is a non-positive integer, e.g., $\alpha_{P+1}=-N$, $N\in\ZZ_{\geq 0}$, the hypergeometric series becomes a polynomial. In particular, a terminating Gauss hypergeometric function for the parameter choice relevant here represents a Gegenbauer polynomial:
\be
\label{Gegenbauer_def}
C_N^{(\epsilon)}(\xi)
=
\frac{(2\epsilon)_N}{N!}
{}_2F_1
\left[
\begin{array}{c}
-N,\ N+2\epsilon
\\
\epsilon+\frac12
\end{array}
\Bigg|\,\frac{1-\xi}{2}
\right]\,,
\qquad
N\in\ZZ_{\geq0}\,.
\ee
For the first few values of $N$, one has
\be
\label{Gegenbauer_values}
C_0^{(\epsilon)}(\xi) = 1\,,
\qquad
C_1^{(\epsilon)}(\xi) = 2\epsilon \xi\,,
\qquad
C_2^{(\epsilon)}(\xi) = 2\epsilon(1+\epsilon)\xi^2-\epsilon\,.
\ee
When the argument of a terminating series is unity, several summation formulas are available, provided that parameters satisfy the balance relation:
\be
\label{Balance}
1 + \sum_{i=1}^{P+1}\alpha_i = \sum_{j=1}^P \beta_j\,.
\ee
For $P=2$, Saalschutz's theorem gives
\be
\label{3F2_Saalschutz}
{}_3F_2
\left[
\begin{array}{c}
-N\,,\;\alpha_1\,,\;\alpha_2
\\
\beta_1\,,\;\beta_2
\end{array}
\Bigg|\,1
\right]
=
\frac{
(\beta_1-\alpha_1)_N
(\beta_1-\alpha_2)_N
}{
(\beta_1)_N
(\beta_1-\alpha_1-\alpha_2)_N
}\,.
\ee
For $P=3$, Whipple's identity gives
\be
\label{4F3_Whipple}
\begin{aligned}
&{}_4F_3
\left[
\begin{array}{c}
-N\,,\;\alpha_1\,,\;\alpha_2\,,\;\alpha_3
\\
\beta_1\,,\;\beta_2\,,\;\beta_3
\end{array}
\Bigg|\,1
\right]
\\[4pt]
&\qquad =
\frac{
(\beta_2-\alpha_1)_N
(\beta_3-\alpha_1)_N
}{
(\beta_2)_N
(\beta_3)_N
}
{}_4F_3
\left[
\begin{array}{c}
-N\,,\;\alpha_1\,,\;\beta_1-\alpha_2\,,\;\beta_1-\alpha_3
\\
\beta_1\,,\;1+\alpha_1-\beta_2-N\,,\;1+\alpha_1-\beta_3-N
\end{array}
\Bigg|\,1
\right]\,.
\end{aligned}
\ee

\paragraph{Analytic continuation.}
\be
\label{3F2_continuation}
{}_3F_2
\left[
\begin{array}{c}
\alpha_1,\ \alpha_2,\ \alpha_3 \\
\beta_1,\ \beta_2
\end{array}
\Bigg|\, \xi
\right] = \sum_{i=1}^3 \cC_i (-\xi)^{-\alpha_i}
{}_3F_2
\left[
\begin{array}{c}
\alpha_i,\ 1+\alpha_i-\beta_1,\ 1+\alpha_i-\beta_2 \\
1+\alpha_i-\alpha_j,\ 1+\alpha_i-\alpha_k
\end{array}
\Bigg|\, \frac{1}{\xi}
\right]\,,
\ee
where $j,k\in\{1,2,3\}\setminus\{i\}$ with $j\neq k$, and the coefficients are given by
\be
\label{3F2_continuation_coefficients}
\cC_i =
\Gamma\left[
\begin{array}{c c c c}
\beta_1\,,\;\beta_2\,,\;\alpha_j-\alpha_i\,,\;\alpha_k-\alpha_i
\\
\alpha_j\,,\;\alpha_k\,,\;\beta_1-\alpha_i\,,\;\beta_2-\alpha_i
\end{array}
\right]\,,
    \quad
    \alpha_i-\alpha_j \notin \ZZ\,,
    \quad i\neq j\,.
\ee

\section{Details on analytic continuation}
\label{app:diagonal_continuation}
This appendix supports the content of Section \bref{sec:closed-form}, where we derived the closed-form formula for the thermal conformal block \eqref{th_block_even_spin}.

Consider the diagonal conformal block \eqref{diagonal_block_HOR_even}, written in the simplified notation
\be
\label{analytic_1}
F_{\dl_\phi,2N}(Z)
=(-4Z)^{\frac{\dl_\phi}{2}}
\sum_{r=0}^{N} A^{(r)}
{}_3F_2
\left[
\begin{array}{c}
\alpha_1^{(r)}\,,\;
\alpha_2^{(r)}\,,\;
\alpha_3^{(r)}
\\
\beta_1^{(r)}\,,\;
\beta_2^{(r)}
\end{array}
\Bigg|\, Z
\right] \,,
\ee
where
\be
\label{analytic_2}
\begin{split}
\alpha_1^{(r)} &= \frac{\dl_\phi}{2}-a\,,
\quad
\alpha_2^{(r)} = \frac{\dl_\phi}{2}+a+r\,,
\quad
\alpha_3^{(r)} = \frac{\dl_\phi}{2}-\epsilon\,,
\\
\beta_1^{(r)} &= \dl_\phi-\epsilon\,,
\quad
\beta_2^{(r)} = \frac{\dl_\phi+1}{2}+r \,,
\end{split}
\ee
and
\be
\label{analytic_3}
A^{(r)} =
\binom{N}{r}
\frac{\left(\frac{\dl_\phi+1}{2}\right)_{N}
\left(a+\frac12\right)_r
\left(\epsilon+N\right)_r
\left(\frac{\dl_\phi}{2}-N-\epsilon-a\right)_{N-r}
}{\left(\frac{\dl_\phi}{2}-a\right)_{N}
\left(\frac{\dl_\phi+1}{2}-N-\epsilon\right)_{N}
\left(\frac{\dl_\phi+1}{2}\right)_r
}
\,,
\ee
with $a$ given in \eqref{diagonal_a_b}.

Applying the analytic continuation formula \eqref{3F2_continuation} term by term to each ${}_3F_2$ function in \eqref{analytic_1} yields the three branches introduced in \eqref{analytic_4}:
\be
\label{analytic_5}
H_{i}(Q) =
\left(-\frac{4}{Q}\right)^{\frac{\dl_\phi}{2}}
\sum_{r=0}^N
A^{(r)} \cC_i^{(r)} (-Q)^{\alpha_i^{(r)}}
{}_3F_2
\left[
\begin{array}{c}
\alpha_i^{(r)}, 1+\alpha_i^{(r)}-\beta_1^{(r)}, 1+\alpha_i^{(r)}-\beta_2^{(r)} \\
1+\alpha_i^{(r)}-\alpha_j^{(r)}, 1+\alpha_i^{(r)}-\alpha_k^{(r)}
\end{array}
\Bigg| Q
\right]\,,
\ee
where $j,k\in\{1,2,3\}\setminus\{i\}$ with $j\neq k$, and $\cC_i^{(r)}$ is obtained from \eqref{3F2_continuation_coefficients} by substituting \eqref{analytic_2}. We assume general non-resonant parameters, $\alpha_i^{(r)}-\alpha_j^{(r)}\notin\ZZ$, which requires $2a\notin\ZZ$ and $a\pm\epsilon\notin\ZZ$. Resonant cases may be treated separately if needed.\footnote{One such case occurs at the self-dual exchanged dimension $\dl=d/2$, i.e., $a=0$; see \cite{Alkalaev:2024jxh, Alkalaev:2026sha}.}

Let us now examine each branch separately and recast it into the factorized form \eqref{H_general_form}.

\paragraph{First branch.}
For $i=1$, substituting \eqref{analytic_2} into \eqref{analytic_5} yields
\be
\label{branch_1}
\begin{aligned}
H_1(Q)
={}&
(-Q)^{-a}
\Gamma\left[
\begin{array}{c c c c}
\dl_\phi-\epsilon\,,\;
\frac{\dl_\phi+1}{2}\,,\;
2a\,,\;
a-\epsilon
\\
\frac{\dl_\phi}{2}+a\,,\;
\frac{\dl_\phi}{2}-\epsilon\,,\;
\frac{\dl_\phi}{2}+a-\epsilon\,,\;
a+\frac12
\end{array}
\right]
\\
&\times
\frac{
4^{\frac{\dl_\phi}{2}}
\left(\frac{\dl_\phi+1}{2}\right)_{N}
}{
\left(\frac{\dl_\phi}{2}-a\right)_{N}
\left(\frac{\dl_\phi+1}{2}-N-\epsilon\right)_{N}
}
\sum_{r=0}^{N}
\binom{N}{r}
\frac{
(\epsilon+N)_r
(2a)_r
\left(\frac{\dl_\phi}{2}-N-\epsilon-a\right)_{N-r}
}{
\left(\frac{\dl_\phi}{2}+a\right)_r
}
\\[4pt]
&\times
{}_3F_2
\left[
\begin{array}{c}
\frac{\dl_\phi}{2}-a\,,\;
1-\frac{\dl_\phi}{2}-a+\epsilon\,,\;
\frac12-a-r
\\
1-a+\epsilon\,,\;
1-2a-r
\end{array}
\Bigg|\, Q
\right] \,.
\end{aligned}
\ee
Using the $\Gamma$-function identity \eqref{gamma_1} together with the Pochhammer identities \eqref{Pochhammer_binomial} and \eqref{Pochhammer_reverse_shift}, we bring this expression into the form \eqref{H_general_form}. The $Q$-independent prefactor is
\be
\label{branch_1_B}
\begin{aligned}
B_1
={}&
4^{\frac{\dl_\phi}{2}}\,
\Gamma\left[
\begin{array}{c c c c}
\dl_\phi-\epsilon\,,\;
2a\,,\;
a-\epsilon\,,\;
\frac{\dl_\phi+1}{2}
\\
\frac{\dl_\phi}{2}-\epsilon\,,\;
\frac{\dl_\phi}{2}+a-\epsilon\,,\;
a+\frac12\,,\;
\frac{\dl_\phi}{2}+a
\end{array}
\right]
\\
&\times
\frac{
\left(\frac{\dl_\phi+1}{2}\right)_N
\left(1-\frac{\dl_\phi}{2}+\epsilon-a\right)_N
}{
\left(\frac{\dl_\phi}{2}+a\right)_N
\left(\frac{1-\dl_\phi}{2}+\epsilon\right)_N
}\,,
\end{aligned}
\ee
and the $Q$-dependent power series reads
\be
\label{branch_1_E}
\begin{aligned}
\cE_1(Q)
={}&
\frac{
\left(\frac{\dl_\phi}{2}+a\right)_N
\left(1+\epsilon+a-\frac{\dl_\phi}{2}\right)_N
}{
\left(\frac{\dl_\phi}{2}-a\right)_N
\left(1+\epsilon-a-\frac{\dl_\phi}{2}\right)_N
}
\sum_{r=0}^{N}
\frac{
(-N)_r
(2a)_r
(\epsilon+N)_r
}{
r!\,
\left(\frac{\dl_\phi}{2}+a\right)_r
\left(1+\epsilon+a-\frac{\dl_\phi}{2}\right)_r
}
\\[4pt]
&\times
{}_3F_2
\left[
\begin{array}{c}
\frac{\dl_\phi}{2}-a\,,\;
1-\frac{\dl_\phi}{2}-a+\epsilon\,,\;
\frac12-a-r
\\
1-a+\epsilon\,,\;
1-2a-r
\end{array}
\Bigg|\, Q
\right] \,.
\end{aligned}
\ee
At $Q=0$, each ${}_3F_2$ function in \eqref{branch_1_E} equals unity, and the normalization \eqref{E_normalization} follows from Saalschutz's theorem \eqref{3F2_Saalschutz}. The symmetry \eqref{E_symmetry} is manifest.

\paragraph{Second branch.}
For $i=2$, the function \eqref{analytic_5} is already in the factorized form \eqref{H_general_form}. The $Q$-independent prefactor is
\be
\label{branch_2_B}
\begin{aligned}
B_2
={}&
4^{\frac{\dl_\phi}{2}}\,
\Gamma\left[
\begin{array}{c c c c}
\dl_\phi-\epsilon\,,\;
\frac{\dl_\phi+1}{2}\,,\;
-2a\,,\;
-\epsilon-a
\\
\frac{\dl_\phi}{2}-a\,,\;
\frac{\dl_\phi}{2}-\epsilon\,,\;
\frac{\dl_\phi}{2}-\epsilon-a\,,\;
\frac12-a
\end{array}
\right]
\\
&\times
\frac{
\left(\frac{\dl_\phi+1}{2}\right)_{N}
\left(\frac{\dl_\phi}{2}-N-\epsilon-a\right)_{N}
}{
\left(\frac{\dl_\phi}{2}-a\right)_{N}
\left(\frac{\dl_\phi+1}{2}-N-\epsilon\right)_{N}
}\,.
\end{aligned}
\ee
Using \eqref{Pochhammer_2}, we can show that it is related to \eqref{branch_1_B} via the shadow transformation of $\dl$:
\be
\label{B21}
B_2 = B_1\big|_{a\to-a}\,.
\ee
The $Q$-dependent power series is given by
\be
\begin{aligned}
\cE_2(Q) =&
\sum_{r=0}^{N}
\binom{N}{r}
\frac{
\left(a+\frac12\right)_r
(\epsilon+N)_r
}{
(1+2a)_r
(1+\epsilon+a)_r
}
(-Q)^r
\\[4pt]
&\times
{}_3F_2
\left[
\begin{array}{c}
\frac{\dl_\phi}{2}+a+r\,,\;
1-\frac{\dl_\phi}{2}+a+\epsilon+r\,,\;
\frac12+a
\\
1+2a+r\,,\;
1+a+\epsilon+r
\end{array}
\Bigg|\, Q
\right]\,.
\end{aligned}
\ee
At $Q=0$, this series is manifestly normalized in accordance with \eqref{E_normalization}. Unlike in \eqref{branch_1_E}, each summand here contains an additional factor of $(-Q)^r$. This expression can be further simplified. To this end, we replace the hypergeometric function ${}_3 F_2$ by its defining series \eqref{PFQ_def}:
\be
\begin{aligned}
\cE_2(Q)
={}&
\sum_{r=0}^{N}
\frac{
\left(a+\frac12\right)_r
(\epsilon+N)_r (-N)_r
}{
(1+2a)_r
(1+\epsilon+a)_r
}
\frac{Q^r}{r!}
\\[4pt]
&\times
\sum_{m=0}^{\infty}
\frac{
\left(\frac{\dl_\phi}{2}+a+r\right)_m
\left(1-\frac{\dl_\phi}{2}+a+\epsilon+r\right)_m
\left(\frac12+a\right)_m
}{
(1+2a+r)_m
(1+a+\epsilon+r)_m
}
\frac{Q^m}{m!}\,,
\end{aligned}
\ee
where we have used \eqref{Pochhammer_binomial}. Applying \eqref{Pochhammer_duplication} and shifting the summation index to $M=m+r$, we recognize the finite sum over $r$ as a generalized hypergeometric function ${}_4F_3$ \eqref{PFQ_def}:
\be
\begin{aligned}
\cE_2(Q)
={}&
\sum_{M=0}^{\infty}
\frac{
\left(\frac{\dl_\phi}{2}+a\right)_M
\left(1-\frac{\dl_\phi}{2}+a+\epsilon\right)_M
\left(\frac12+a\right)_M
}{
(1+2a)_M
(1+a+\epsilon)_M
}
\frac{Q^M}{M!}
\\[4pt]
&\times
{}_4F_3
\left[
\begin{array}{c}
-N\,,\;-M\,,\;a+\frac12\,,\;\epsilon+N
\\
\frac{\dl_\phi}{2}+a\,,\;
1-\frac{\dl_\phi}{2}+a+\epsilon\,,\;
\frac12-a-M
\end{array}
\Bigg|\,1
\right] \,.
\end{aligned}
\ee
This terminating ${}_4F_3(1)$ series is balanced according to \eqref{Balance}. Therefore, applying Whipple's identity \eqref{4F3_Whipple} yields
\be
\begin{aligned}
\cE_2(Q)
={}&
\frac{
\left(\frac{\dl_\phi}{2}-a\right)_N
\left(\frac{\dl_\phi}{2}-N-\epsilon+a\right)_N
}{
\left(\frac{\dl_\phi}{2}+a\right)_N
\left(\frac{\dl_\phi}{2}-N-\epsilon-a\right)_N
}
\\
&\times
\sum_{M=0}^{\infty}
\frac{
\left(\frac{\dl_\phi}{2}+a\right)_M
\left(1-\frac{\dl_\phi}{2}+a+\epsilon\right)_M
\left(\frac12+a\right)_M
}{
(1+2a)_M
(1+a+\epsilon)_M
}
\frac{Q^M}{M!}
\\
&\times
{}_4F_3
\left[
\begin{array}{c}
-N\,,\;\epsilon+N\,,\;\frac12-a\,,\;-2a-M
\\
\frac{\dl_\phi}{2}-a\,,\;
1-\frac{\dl_\phi}{2}+\epsilon-a\,,\;
\frac12-a-M
\end{array}
\Bigg|\,1
\right] \,.
\end{aligned}
\ee
Replacing the hypergeometric function ${}_4F_3$ with its defining finite series \eqref{PFQ_def}, changing the order of summation, and applying \eqref{Pochhammer_duplication}, \eqref{Pochhammer_1}, and \eqref{Pochhammer_2}, we finally obtain
\be
\label{branch_2_E}
\begin{aligned}
\cE_2(Q)
={}&
\frac{
\left(\frac{\dl_\phi}{2}-a\right)_N
\left(1+\epsilon-a -\frac{\dl_\phi}{2}\right)_N
}{
\left(\frac{\dl_\phi}{2}+a\right)_N
\left(1+\epsilon+a-\frac{\dl_\phi}{2}\right)_N
}
\sum_{r=0}^{N}
\frac{
(-N)_r
(-2a)_r
(\epsilon+N)_r
}{r!
\left(\frac{\dl_\phi}{2}-a\right)_r
\left(1-\frac{\dl_\phi}{2}+\epsilon-a\right)_r
}
\\[4pt]
&\times
{}_3F_2
\left[
\begin{array}{c}
\frac{\dl_\phi}{2}+a\,,\;
1-\frac{\dl_\phi}{2}+a+\epsilon\,,\;
\frac12+a-r
\\
1+a+\epsilon\,,\;
1+2a-r
\end{array}
\Bigg|\,Q
\right] \,.
\end{aligned}
\ee
Comparing \eqref{branch_2_E} and \eqref{branch_1_E} and using \eqref{B21}, we verify the relation \eqref{H_symmetry} between the two branches. The symmetry \eqref{E_symmetry} is manifest.

\paragraph{Third branch.}
For $i=3$, the function \eqref{analytic_5} is given in a factorized form \eqref{H_general_form}. The $Q$-independent prefactor is
\be
\label{branch_3_B}
\begin{aligned}
B_3
={}&
4^{\frac{\dl_\phi}{2}}\,
\Gamma\left[
\begin{array}{c c c c}
\dl_\phi-\epsilon\,,\;
\epsilon-a\,,\;
\epsilon+a\,,\;
\frac{\dl_\phi+1}{2}
\\
\frac{\dl_\phi}{2}+a\,,\;
\frac{\dl_\phi}{2}\,,\;
\epsilon+\frac12\,,\;
\frac{\dl_\phi}{2}-a
\end{array}
\right]
\\
&\times
\frac{
\left(\frac{\dl_\phi+1}{2}\right)_N
\left(1+\epsilon+a-\frac{\dl_\phi}{2}\right)_N
}{
\left(\frac{\dl_\phi}{2}-a\right)_N
\left(\frac{1-\dl_\phi}{2}+\epsilon\right)_N
}\,.
\end{aligned}
\ee
The $Q$-dependent power series is
\be
\label{branch_3_E}
\begin{aligned}
\cE_3(Q)
={}&
\sum_{r=0}^{N}
\frac{(-N)_r
\left(a+\frac12\right)_r
(\epsilon+N)_r
(\epsilon+a)_r
}{
r!
\left(\epsilon+\frac12\right)_r
\left(\frac{\dl_\phi}{2}+a\right)_r
\left(1+\epsilon+a-\frac{\dl_\phi}{2}\right)_{r}
}
\\[4pt]
&\times
{}_3F_2
\left[
\begin{array}{c}
\frac{\dl_\phi}{2}-\epsilon\,,\;
1-\frac{\dl_\phi}{2}\,,\;
\frac12-\epsilon-r
\\
1-\epsilon+a\,,\;
1-\epsilon-a-r
\end{array}
\Bigg|\,Q
\right] \,.
\end{aligned}
\ee
In deriving \eqref{branch_3_B} and \eqref{branch_3_E}, we used the identities \eqref{gamma_1}, \eqref{Pochhammer_reverse_shift}, \eqref{Pochhammer_2}, and \eqref{Pochhammer_binomial}. At $Q=0$, the power series \eqref{branch_3_E} reduces to a terminating balanced ${}_4F_3(1)$ series, for which no general product formula is available. Thus, unlike $\cE_1$ and $\cE_2$, the function $\cE_3$ is not normalized to unity. The symmetry \eqref{E_symmetry} remains manifest in this case.

\paragraph{Coefficients.}

Given \eqref{branch_1_B}, \eqref{branch_2_B}, and \eqref{branch_3_B}, we can evaluate the coefficients \eqref{S_def} entering the decomposition of the analytically continued \fcpw \eqref{CPW_diagonal_app}:
\be
\begin{aligned}
\label{S_branches}
    S_1
    &={}
    4^a \pi^{1+\epsilon}\,
    \Gamma\left[
    \begin{array}{c c c}
    a\,,\;
    \frac{\dl_\phi}{2}+N\,,\;
    1+\epsilon-a-\frac{\dl_\phi}{2}+N
    \\
    1+\epsilon-a\,,\;
    \frac{\dl_\phi}{2}+a+N\,,\;
    1+\epsilon-\frac{\dl_\phi}{2}+N
    \end{array}
    \right]\,,\\
    S_2
    &= S_1\big|_{a\to-a}\,,\\
    S_3 &= 0\,,
\end{aligned}
\ee
where we used \eqref{gamma_reflection} and \eqref{gamma_duplication}. The third coefficient vanishes \eqref{third_branch_cancellation}, leading to the cancellation of the third, auxiliary branch from the \fcpw \eqref{tcpw_preliminary}.



\providecommand{\href}[2]{#2}\begingroup\raggedright\endgroup

\end{document}